\documentclass{article}

\usepackage[numbers,sort&compress]{natbib}
\usepackage{epstopdf}
\usepackage{tikz}
\usepackage[mathscr]{eucal}
\usepackage{amsthm}
\usepackage{amsmath}
\usepackage{amssymb}
\usepackage{wasysym}
\usepackage{upgreek}
\usepackage{mathrsfs}
\usepackage{subcaption}
\usepackage{marginnote}
\usepackage{float}
\usepackage{graphicx}
\usepackage{color}
\usepackage{xcolor}
\usepackage{array,booktabs}
\usepackage[utf8]{inputenc}
\usepackage{newunicodechar}
\usepackage{hyperref}

\numberwithin{equation}{section}

\begin{document}
	
	\title{A note on conformal bootstrap for SLE and beyond}
	
	\author{Yifei He\\
	[2.0mm]
	Laboratoire de Physique de l'\'Ecole Normale Supérieure, ENS, Université PSL,\\
	CNRS, Sorbonne Université, Université Paris Cité, F-75005 Paris, France \footnote{yifei.he@phys.ens.psl.eu}
	}
	
	\date{}
	
	\maketitle
	
	\begin{abstract}
		We present a conformal bootstrap analysis of the generic boundary-bulk-boundary CFT correlation that can describe the probability density of a chordal random curve visiting the neighborhood of a bulk point, including the case of self-avoiding walk. In 2D, given the leading operator in the boundary OPE, if we require this correlation to take the special form of a single power in cross-ratio -- the underlying physical reason unknown to us -- the fractal dimension of SLE follows from the cancellations among conformal blocks. Other critical interface configurations also arise as solutions of such cancellations. This provides a new perspective on random geometry using conformal bootstrap, and hints at a new physical principle for non-unitary CFTs.
	\end{abstract}
	
	\tableofcontents
	
	\section{Introduction and setup}
	Schramm-Loewner evolution (SLE) \cite{schramm1999scalinglimitslooperasedrandom} is a family of critical random curves that describe the scaling limit of interfaces in 2D critical statistical mechanical models. The most familiar example of such interface is the Ising domain wall anchored on the boundary of half plane. Although conformal field theory (CFT) is a powerful tool to study the statistical models in 2D, the geometrical aspects of critical phenomena is not straightforward to understand in the algebraic approach. SLE, on the other hand, provided a way to directly look at interfaces in the continuum in terms of stochastic processes. To sketch the idea, the random curve can be seen as a growth process from the boundary of upper half plane. The tip of the growth can be mapped continuously to the boundary by an analytic function where the image is given by a 1D Brownian motion with diffusion constant $\kappa$. This way, one obtains a one-parameter $\kappa$ family of critical random curves called SLE$_{\kappa}$. 
	Depending on the values of $\kappa$, there are different phases of SLE: for $0\le\kappa\le4$ (dilute phase), the curve is simple, and for $4\le \kappa\le 8$ (dense phase) the curve touches the boundary and itself. For $\kappa>8$, the curve fills the half plane. These are directly related to geometrical objects in 2D Potts and $O(n)$ models. A few well-known examples are:
	\begin{itemize}
		\item SLE$_2$: loop-erasing random walk
		\item SLE$_{8/3}$: self-avoiding walk (SAW)
		\item SLE$_{3}$: Ising cluster boundary
		\item SLE$_6$: percolation cluster boundary
		\item SLE$_8$: boundary of uniform spanning tree
	\end{itemize}
	Many of their properties such as critical exponents (many predicted previously in CFT, see e.g. \cite{PhysRevLett.57.3179,Saleur:1987rn}) were derived using SLE
	\cite{lawler2000valuesbrownianintersectionexponents,lawler2000valuesbrownianintersectionexponents2,Lawler_2002}. In particular, the fractal dimension of SLE$_\kappa$ is given by \cite{Beffara_2008}:
	\begin{equation}
		D_F=1+\frac{\kappa}{8}
	\end{equation}
	
	SLE provided an interesting probabilistic way to view geometrical objects in 2D critical systems. Furthermore, its connections with CFT and local operators were also made in a series of work \cite{Bauer:2002qn,Bauer:2002tf,Bauer:2003dia,Bauer:2003vu,Bauer:2003kd,werner2003conformalrestrictionrelatedquestions,friedrich2002conformalfieldsrestrictionproperties}. In the language familiar to CFT practitioners, the $\kappa$ parameter is related to the central charge of the CFT as\footnote{for people who are familiar with the loop model CFT language, $\beta=\frac{2}{\sqrt{\kappa}}$}
	\begin{equation}
		c=\frac{(6-\kappa)(3\kappa-8)}{2\kappa}
	\end{equation}
	The endpoints of SLE, in the CFT context, correspond to operators in the Coulomb gas language \cite{Nienhuis:1984wm}. More precisely, using the convention
	\begin{equation}
		h_{r,s}=\frac{(-\kappa +\kappa  r-4 s+4) (\kappa +\kappa  r-4 s-4)}{16 \kappa }
	\end{equation}
	the boundary and bulk $n$-leg operators can be seen as creating $n$ SLE curves:
	\begin{equation}\label{legoperators}
		\begin{aligned}
			\Psi_{1,n+1}:&\;\; h_{1,n+1}=\frac{n (-\kappa +2 n+4)}{2 \kappa }\\
			\Phi_{0,n/2}:&\;\; 
			\Delta_{0,n/2}=2h_{0,n/2}=\frac{(-\kappa +2 n+4) (\kappa +2 n-4)}{8 \kappa }
		\end{aligned}
	\end{equation}
	Pictorially:
	\begin{equation}
		\includegraphics[width=0.4\textwidth]{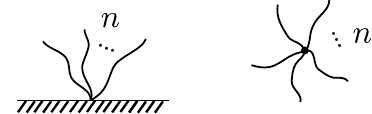}
	\end{equation}
	Here and below, we use $\Delta$ to denote the dimension of a bulk operator $\Phi$ and $h$ to denote the dimension of a boundary operator $\Psi$ (with appropriate subscript).
	For a physical review of SLE, we refer the interested readers to \cite{Cardy:2005kh,Bauer:2006gr}.
		
	\smallskip
	
	Although interesting, the SLE techniques involve uniformization maps and are difficult to generalize to higher dimension. In this note, rather, we take it as a motivation for understanding how such random geometric objects arise from a generic CFT consideration, using the conformal bootstrap approach. Starting from now, our description will be more generic: we start with observables involving ensembles of random curves in generic D, with the occasional mentioning of SLE in 2D. The subsequent conformal bootstrap study will be agnostic about geometrical objects.
	
	\paragraph{Chordal ensemble}
	We consider the chordal ensemble of random curves anchored on the boundary of a domain $\mathbb{D}$ in $D$ dimensions, with assigned weight $z^{|\gamma|}$, where $|\gamma|$ is the length of the curve $\gamma$. The partition function of the ensemble of curves is given by \cite{Dnotes,DenisPaper}
	\begin{equation}
		Z_{\mathbb{D}}=\sum_{\gamma\subset \mathbb{D}}z^{|\gamma|}
	\end{equation}
	In the following, for convenience, we always choose the domain $\mathbb{D}$ to be the upper half space $\mathbb{H}$ and denote the two points as $x_0,x_\infty$ on the $D-1$ dimensional boundary. Consider the system arising from the scaling limit of a critical lattice model, as the lattice spacing $a\to 0$, the partition function vanishes as
	\begin{equation}\label{pf}
		Z_{\mathbb{H}}=a^{2b}\langle\Psi_{\diamond}(x_{\infty})\Psi_{\diamond}(x_0)\rangle_{\mathbb{H}}
	\end{equation}
	The $b$ here is the boundary exponent and $\langle\Psi_{\diamond}\Psi_{\diamond}\rangle$ is a CFT 2-point function on the boundary. We will normalize this boundary 2-point function to be 1:
	\begin{equation}
		\langle \Psi_{\diamond}|\Psi_{\diamond}\rangle=1
	\end{equation}
	The boundary local operator $\Psi_{\diamond}$ has the interpretation of emitting the curve (e.g. SAW) and its scaling dimension is
	\begin{equation}\label{brelation}
		h_{\diamond}=b
	\end{equation}
	In 2D, $h_{\diamond}$ is given by the boundary $1$-leg operator 
	\begin{equation}\label{diaSLE}
		\Psi_{\diamond}=\Psi_{1,2},\;\;\;h_{\diamond}=h_{1,2}
	\end{equation}
	Note that in 2D, this is a Kac operator with null descendants and thus its CFT correlations satisfy differential equations. However, we will not use this fact below.
	
\begin{figure}[t]
	\centering
	\includegraphics[width=0.5\textwidth]{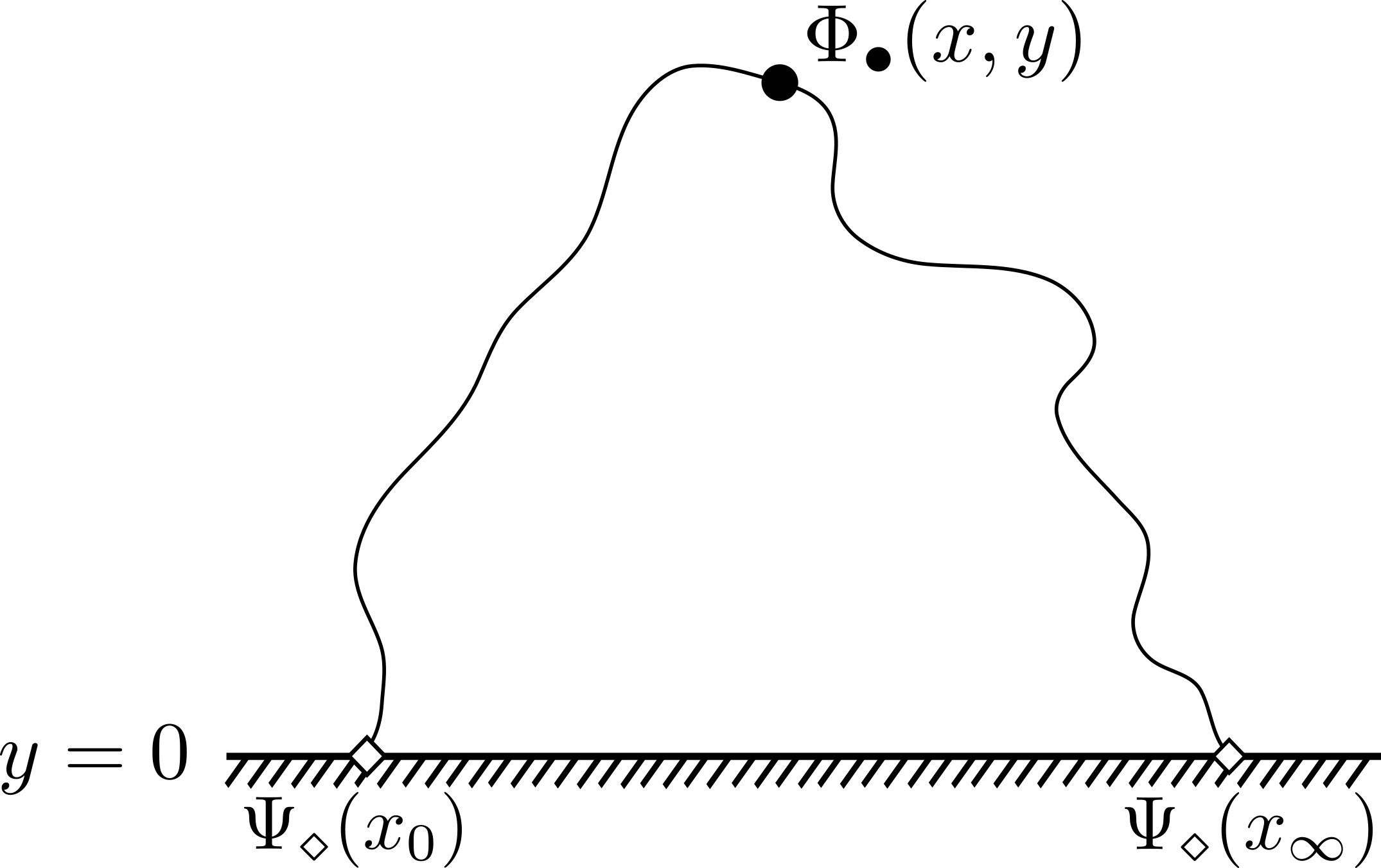}
	\caption{Bulk visiting probability density is expressed as a boundary-bulk-boundary CFT correlation $\langle\Psi_{\diamond}\Phi_{\bullet}\Psi_{\diamond}\rangle$. Here $(x,y)$ is a bulk point in $D$ dimensions and $x_0,x_\infty$ are on the $D-1$ dimensional boundary at $y=0$.}
	\label{bbbpicture}
\end{figure}

	\paragraph{Bulk visiting probability density}
	Consider now the event of the curve visiting a ball $B_{\epsilon}(\vec{x})$ centered at a bulk point $\vec{x}$ with radius $\epsilon$. 
	When the ball $B_{\epsilon}(\vec{x})$ shrinks to a point, namely when $\epsilon\to 0$, one can define a local operator $\Phi_{\bullet}(\vec{x})$ conditioning the curve to visit the neighbourhood of the point $\vec{x}$ \cite{Dnotes,DenisPaper}:
	\begin{equation}\label{pinching}
		\Phi_{\bullet}(\vec{x})\equiv\lim_{\epsilon\to 0}\epsilon^{D_F-D}\Phi_{B_{\epsilon}(\vec{x})},\;\; \Phi_{B_{\epsilon}(\vec{x})}\equiv \mathbb{I}_{\gamma\cap B_{\epsilon}(\vec{x})\neq \emptyset}
	\end{equation}
	The $\Phi_{B_{\epsilon}(\vec{x})}$ here is non-local and conditions the curve to intersect the domain $B_{\epsilon}(\vec{x})$.
	By box counting argument \cite{Dnotes}, the scaling dimension $\Delta_{\bullet}$ of $\Phi_{\bullet}$ is directly related to the fractal dimension $D_F$ of the curve
	\begin{equation}\label{df}
		\Delta_{\bullet}=D-D_F
	\end{equation}
	At criticality, one thus identify a CFT correlation function describing the probability density of the curve $\gamma$ visiting the neighborhood of a point:
	\begin{equation}\label{bulkprob}
		\langle\Psi_{\diamond}(x_0)\Phi_{\bullet}(\vec{x})\Psi_{\diamond}(x_{\infty})\rangle=\lim_{\epsilon\to 0}\epsilon^{D_F-D}\mathbb{P}\left[\gamma\cap B_{\epsilon}(\vec{x})\neq \emptyset\right]
	\end{equation}
	See fig. \ref{bbbpicture} for a depiction of the event with $\vec{x}=(x,y)$. \eqref{bulkprob} is a standard boundary-bulk-boundary correlator \eqref{bulkprob} in a boundary CFT \cite{BINDER199017,Cardy:1984bb}.
	
	For SLE in 2D, it is actually known that \cite{Beffara_2008}
\begin{equation}\label{chordalcft}
	\langle\Psi_{\diamond}(0)\Phi_{\bullet}(x,y)\Psi_{\diamond}(\infty)\rangle\propto y^{-\Delta_{\bullet}}\left(\frac{y^2}{x^2+y^2}\right)^\frac{8-\kappa}{2\kappa},\;\; \Phi_{\bullet}=\Phi_{0,1},\;\; \Psi_{\diamond}=\Psi_{1,2}
\end{equation}
\eqref{chordalcft} is known as SLE Green's function, and the operator $\Phi_{\bullet}$ is the 2-leg operator \eqref{legoperators} in the Coulomb gas language.
 	
	\medskip
		
	In the following, however, we will pretend that we do not know these information on SLE, the boundary and bulk operator dimensions \eqref{diaSLE} and \eqref{chordalcft}. We will analyze a {\it generic} boundary-bulk-boundary correlator $\langle\Psi_{\diamond}\Phi_{\bullet}\Psi_{\diamond}\rangle$ from the conformal bootstrap perspective, by writing its conformal block expansion (global and Virasoro in 2D). We will see that with a given leading operator in the boundary operator product expansion (OPE), the operators $\Psi_{\diamond},\Phi_{\bullet}$ for SLE follow from cancellations among conformal blocks due to an additional assumed properties \eqref{assump} (see below). In this way, the SLE probability density is a very special type of CFT correlation function from the bootstrap perspective, and the fractal dimension of SLE is derived from this specialness. Moreover, other isolated solutions arise from such cancellation and can be identified with other random geometrical configurations.

	The 2D calculation requires computing the Virasoro conformal block for a given operator in the boundary OPE and identifying relations among global conformal blocks. To the best of our knowledge, we do not know such an expression in closed form. We compute it up to level 4 in a Virasoro family which is enough to make our observation. Since this is a quite tedious computation, we give the details in appendix \ref{virblock} to avoid distracting the readers from the main message. Additionally, we summarize in appendix \ref{globlock} the global conformal block expansion originally studied in \cite{Karch:2018uft}.
	
	\section{Conformal bootstrap consideration}\label{bootstrap}
	
	We would like to understand the bulk visiting probability density \eqref{bulkprob} 
	\begin{equation}\label{bbb1} 
		\langle\Psi_{\diamond}(x_0)\Phi_{\bullet}(x,y)\Psi_{\diamond}(x_{\infty})\rangle
	\end{equation}
	from a generic CFT point of view, in particular, how the dimensions of the operators $\Psi_{\diamond}$ and $\Phi_{\bullet}$ encoding boundary exponent $b$ and fractal dimension $D_F$ as in \eqref{brelation} and \eqref{df} can be constrained.
	
	The quantity in \eqref{bbb1} is a standard boundary-bulk-boundary correlator in boundary CFT \cite{BINDER199017,Cardy:1984bb}. It can be written in a generic form in terms of global conformal block expansion (we put $x_0=0,x_{\infty}=\infty$) \cite{Karch:2018uft}:
	\begin{equation}\label{bbbblockglobal}
		\langle\Psi_{\diamond}(0)\Phi_{\bullet}(x,y)\Psi_{\diamond}(\infty)\rangle=y^{-\Delta_{\bullet}}\sum_\ell\mathcal{A}_\ell\chi^{\frac{h_\ell}{2}}{}_2F_1\left(\frac{h_\ell}{2},\frac{h_\ell}{2},\frac{3}{2}-\frac{D}{2}+h_\ell,\chi\right)
	\end{equation}
	where we have defined the conformal cross ratio in this context
	\begin{equation}\label{chi0}
		\chi=\frac{y^2}{x^2+y^2}
	\end{equation}
	Thus, for $\chi\to 0$ for example (corresponding to $y\to 0$ i.e. the boundary limit), this is given by a series expansion in $\chi$.
	Note that the conformal block expansion \eqref{bbbblockglobal} applies for generic dimensions. In 3D, the $x$ in \eqref{chi0} would be a 2D vector.
	
	The conformal block expansion comes from the following operator algebra: the boundary OPE of the bulk operator $\Phi_{\bullet}$ is given by a series of boundary operators that live on the $y=0$ plane: \cite{Diehl:1981jgg,Cardy:2005kh}
	\begin{equation}\label{BOE}
		\begin{aligned}
				\Phi_{\bullet}(x,y)= &y^{-\Delta_\bullet}\sum_{l}y^{h_{l}}\mu_{\bullet l}\Psi_l(x)\\
				=&y^{-\Delta_\bullet}y^{h_{\vee}}\mu_{\bullet \vee}\Psi_\vee(x)+\ldots
		\end{aligned}
	\end{equation}
	where we denote the leading operator in $\sum_{l}$ as $\Psi_{\vee}$.
	The boundary 3-point functions of $\Psi_{\diamond}$ with $\Psi_l$
	\begin{equation}
		\langle\Psi_{\diamond}(0)\Psi_l(x)\Psi_{\diamond}(\infty)\rangle=\frac{C_{\diamond\diamond l}}{x^{h_l}}
	\end{equation}
	for the descendant operators can be computed from the primary operators using conformal algebra and these are summed into the conformal blocks. The $\ell$ in the sum \eqref{bbbblockglobal} thus go over the primary operators in the OPE \eqref{BOE} and the coefficients $\mathcal{A}_\ell$ come from the data:
	\begin{equation}
		\mathcal{A}_\ell=\mu_{\bullet \ell}C_{\diamond\diamond \ell}
	\end{equation}
	We see that the correlation functions \eqref{bbb1} is completely determined by the following set of data of the CFT:
	\begin{equation}\label{SAWchordaldata}
		\{\mathcal{A}_\ell\},\;\; \{h_\ell\},\;\; \Delta_{\bullet}
	\end{equation}
	
	\medskip
	
	In the case of SAW \cite{Dnotes} (regardless of the dimension), the leading operator $\Psi_{\vee}$ is given by the stress-energy tensor due to restriction property  \cite{Lawler_2003,werner2003conformalrestrictionrelatedquestions}:
	\begin{equation}\label{resb}
		\Phi_{\bullet}(x,y)\sim y^{-\Delta_{\bullet}}y^{h_T}T(x)+\ldots
	\end{equation}
	where $T$ is the boundary stress energy tensor and $h_T=D$ the space dimension. \footnote{In the bootstrap literature, this is known as the displacement operator \cite{Billo:2016cpy}}	
	In 2D, one directly deduce from here that $c=0$ since this is when the stress energy tensor becomes primary \cite{Dnotes}. So the minimal prediction from conformal restriction in 2D gives
	\begin{equation}\label{2dresmin}
		c=0,\;\; h_\vee=2
	\end{equation}
	More generally, for SLE, the leading operator on the boundary is given by the boundary $2$-leg operator $\Psi_{1,3}$ emitting two curves. The geometrical picture is clear: the leading configuration by bringing the bulk point to the boundary is where the boundary emits two curves.
	Note that at $c=0$ in the dilute phase with $\kappa<4$ one has
	\begin{equation}
		h_{1,3}=2=h_{T}
	\end{equation}
	so the 2-leg operator coincide with the stress-energy tensor. \footnote{In fact, the operators $\Psi_{1,3}$ and $T$ form a logarithmic pair \cite{Gurarie:1999yx} and one encounters logarithmic CFT in this case. This logarithmic structure is not probed by the $\langle \Psi_{\diamond}|\ldots|\Psi_{\diamond}\rangle=\langle \Psi_{1,2}|\ldots|\Psi_{1,2}\rangle$ in the chordal ensemble.}
	
	\subsection{Cancellations in 2D}\label{2dsection}

	Let us now focus on 2D and \eqref{bbbblockglobal} becomes
		\begin{equation}\label{bbbblockglobal2d}
		\langle\Psi_{\diamond}(0)\Phi_{\bullet}(x,y)\Psi_{\diamond}(\infty)\rangle=y^{-\Delta_{\bullet}}\sum_\ell\mathcal{A}_\ell\chi^{\frac{h_\ell}{2}}{}_2F_1\left(\frac{h_\ell}{2},\frac{h_\ell}{2},\frac{1}{2}+h_\ell,\chi\right)
	\end{equation}
		In 2D, we have Virasoro conformal symmetry, so given a leading operator dimension $h_{\vee}$ in the sum \eqref{bbbblockglobal2d}, we actually have all the dimensions\footnote{we are assuming there is not another Virasoro conformal family here}
	\begin{equation}\label{boundaryspec}
		\{h_\ell\}=\{h_{\vee}, h_{\vee}+2,h_{\vee}+4,\ldots\},
	\end{equation}
	of conformal primary operators that are related by Virasoro algebra. In 2D, the relation among the $\mathcal{A}_\ell$'s of different global primaries within the same Virasoro conformal family are fixed so they can be summed into Virasoro conformal block.
	We do not know this Virasoro conformal block in closed form but we can compute them in powers of $\chi$ using the boundary OPE. In the appendix \ref{virblock}, we compute it to a few orders in $\chi$ which is enough to make our claim.
	The result is:
	\begin{equation}\label{general}
		\begin{aligned}
			&\langle\Psi_{\diamond}(0)\Phi_{\bullet}(x,y)\Psi_{\diamond}(\infty)\rangle\\
			=&y^{-\Delta_{\bullet}}\mu_{\bullet \vee}C_{\diamond\diamond \vee}\chi^{\frac{h_{\vee}}{2}}\bigg[1+\frac{h^2_{\vee}}{2(1+2h_{\vee})}\chi+\frac{h_\vee^2(2+h_\vee)^2}{8(1+2h_\vee)(3+2h_\vee)}\chi^2+\mathcal{O}(\chi^3)+\tilde{A}_2\chi\Big(1+\frac{(h_\vee+2)^2}{2(5+2h_{\vee})}\chi+\mathcal{O}(\chi)\Big)\\
			+&(\tilde{\tilde{A}}_4+\ddot{A}_4)\chi^2\Big(1+\mathcal{O}(\chi)\Big)+\ldots\bigg]
		\end{aligned}
	\end{equation}
	We have identified quasi-primaries at level 2 and level 4 (\eqref{Adef}, \eqref{AA} and \eqref{dd}):
	\begin{equation}\label{quas}
		\begin{aligned}
			\tilde{\Psi}_\vee&=\Big(L_{-2}-\frac{3}{2(2h_\vee+1)}L_{-1}^2\Big)\Psi_\vee\\
			\tilde{\tilde{\Psi}}_\vee&=\Big(L_{-2}-\frac{3}{2(2h_\vee+5)}L_{-1}^2\Big)\tilde{\Psi}_\vee\\
			\ddot{\Psi}_\vee&=\Big(L_{-4}-\frac{5}{2(h_\vee+3)} L_{-1}L_{-3}+\frac{5}{(h_\vee+3)(2h_\vee+5)} L_{-1}^2L_{-2}-\frac{15}{4(h_\vee+3)(2h_\vee+3)(2h_\vee+5)} L_{-1}^4\Big)\Psi_\vee
		\end{aligned}
	\end{equation}
	and the coefficients $\tilde{A}_2,\;\;\tilde{\tilde{A}}_4,\;\; \ddot{A}_4$ in \eqref{general} are the conformal data
	\begin{equation}
		\mu_{\bullet\ell}C_{\diamond\diamond\ell}
	\end{equation}
	for the operators \eqref{quas}.
	Using Virasoro symmetry, the $A$'s can be computed and they are in general functions of $\Delta_{\bullet},h_{\diamond},h_{\vee},c$. Explicitly, they are given by (see \eqref{Avircoeff}):
	\begin{equation}\label{Avircoeff1}
		\begin{aligned}
			\tilde{A}_2&=-\frac{2 \left(4 h_\vee h_{\diamond }+h_\vee^2-h_\vee+2
				h_{\diamond}\right) \left(\Delta _{\bullet }+2
				\Delta _{\bullet } h_\vee+h_\vee^2-h_\vee\right)}{\left(2
				h_\vee+1\right) \left(2 c h_\vee+c+16 h_\vee^2-10
				h_\vee\right)}\\
			\tilde{\tilde{A}}_4&=\Big((2 h_\vee+1) (2
			h_\vee+5) (c+8 h_\vee-1) (2 h_\vee (c+8
			h_\vee-5)+c) (2 h_\vee (5 c+8
			h_\vee-41)+15 c+66)\Big)^{-1}\\&\times\Big(2 (h_\vee (h_\vee+4 h_{\diamond }-1)+2
			h_{\diamond }) (h_\vee (h_\vee+4 h_{\diamond
			}+3)+10 h_{\diamond }+2) (3 (c-1) \Delta
			_{\bullet } (5 \Delta _{\bullet }+2)\\&+h_\vee^4
			(5 c+32 \Delta _{\bullet }-51)+2 h_\vee^3 (2
			\Delta _{\bullet } (5 c+8 \Delta _{\bullet
			}-47)+c+45)+h_\vee^2 (2 \Delta _{\bullet }
			(2 (5 c-19) \Delta _{\bullet }+9
			c+41)-c-53)\\&+2 (4 \Delta _{\bullet
			}+1) h_\vee ((5 c+13) \Delta _{\bullet }-3
			c+3)+8 h_\vee^5)\Big)\\
			\ddot{A}_4&=
					\Big((2 h_\vee+1) (2
				h_\vee+3) (2 h_\vee+5) (c+8 h_\vee-1)
				(2 h_\vee (5 c+8 h_\vee-41)+15 c+66)\Big)^{-1}\\
				&\times\Big(h_\vee (h_\vee+3) (h_\vee (h_\vee+8 h_{\diamond
				}-1)+12 h_{\diamond }) (2 \Delta _{\bullet
				} (2 h_\vee+3) (c+2
				h_\vee+2)\\
				&+(h_\vee-1) h_\vee (c+2
				h_\vee-10)-12 \Delta _{\bullet }^2 (2
				h_\vee+3))\Big)
		\end{aligned}
	\end{equation} 

	Let us note that in general, the expansion \eqref{bbbblockglobal2d} is an infinite series in $\chi$.
	Comparing the generic expression \eqref{general} for a boundary-bulk-boundary 3-point function with the SLE Green's function \eqref{chordalcft}, we see that the SLE Green's function \eqref{chordalcft} is very special as a CFT correlator: all the higher powers of $\chi$ from \eqref{general} disappears.
	
	\smallskip
	
	Now, if we start from generic CFT consideration i.e. \eqref{general}, and be agnostic about the conformal data $\Delta_{\bullet},h_{\diamond},h_{\vee},c$ and require this property as an assumption:
	\begin{equation}\label{assump}
		 \colorbox{yellow}{$\langle\Psi_{\diamond}\Phi_{\bullet}\Psi_{\diamond}\rangle\propto y^{-\Delta_{\bullet}}\chi^{\frac{h_{\vee}}{2}}$\; \text{with no higher power in $\chi$}}
	\end{equation}
	we are then forced to cancel the coefficients of higher powers of $\chi$ in the bracket of \eqref{general}.
	\begin{subequations}\label{cancellation}
		\begin{eqnarray}
			&&\frac{h_\vee^2 \left(c-4 \Delta _{\bullet }-8 h_{\diamond
				}-4\right)-8 \Delta _{\bullet } h_{\diamond }+4 h_\vee
				\left(\Delta _{\bullet }+\left(2-4 \Delta _{\bullet
				}\right) h_{\diamond }\right)+6 h_\vee^3}{2 \left(2
				(c-5) h_\vee+c+16 h_\vee^2\right)}=0\\
			&&\frac{h_\vee^2(2+h_\vee)^2}{8(1+2h_\vee)(3+2h_\vee)}+\tilde{A}_2\frac{(h_\vee+2)^2}{2(5+2h_{\vee})}+\tilde{\tilde{A}}_4+\ddot{A}_4=0
		\end{eqnarray}
	\end{subequations}
	This should lead to solutions on the conformal data $\Delta_{\bullet},h_{\diamond},h_{\vee},c$.
	
	\smallskip
	
	Let us consider first the case of SAW. From the minimal requirement of restriction, we plug \eqref{2dresmin} into the conditions \eqref{cancellation} and find four solutions:
	\begin{subequations}\label{4sol}
		\begin{eqnarray}
			h_{\diamond} = \frac{1}{3},&&\Delta
			_{\bullet }=
			\frac{5}{4},\\
			{\color{blue}h_{\diamond} =
				\frac{5}{8},}&&{\color{blue}\Delta _{\bullet }=
				\frac{2}{3},}\\
			h_{\diamond }=
			2,&&\Delta _{\bullet }=
			0,\\
			h_{\diamond }= 0,&&\Delta
			_{\bullet }= 4
		\end{eqnarray}
	\end{subequations}
	where the solution colored {\color{blue}blue} corresponds precisely to 2D SAW. From this, one directly gets the 2D SAW boundary exponent $b$ and fractal dimension $D_F$:
	\begin{equation}
		b=\frac{5}{8},\;\; D_F=\frac{4}{3}
	\end{equation} 
	So in 2D, the conformal block expansion \eqref{general} plus restriction \eqref{2dresmin}, plus the assumption of \eqref{assump} fixes the fractal dimension $D_F$ and the boundary exponent $b$ of SAW.
	
	This in fact applies to SLE in general. Going back to the cancellation condition \eqref{cancellation}, but instead of using the consequence of restriction for SAW, we simply require
	\begin{equation}
		h_{\vee}=h_{1,3}=-1+\frac{8}{\kappa}
	\end{equation}
	i.e., the leading operator in the OPE is the boundary 2-leg operator, we again find four solutions each parameterized by $\kappa$:
	\begin{subequations}\label{4solkappa}
		\begin{eqnarray}
			h_{\diamond} = \frac{8-\kappa}{16},&&\Delta
			_{\bullet }=
			-1+\frac{6}{\kappa},\\
			{\color{blue}h_{\diamond} =
				-\frac{1}{2}+\frac{3}{\kappa},}&&{\color{blue}\Delta _{\bullet }=
				1-\frac{\kappa}{8},}\\
			h_{\diamond }=
			-1+\frac{8}{\kappa},&&\Delta _{\bullet }=
			-\frac{3 \kappa }{32}-\frac{2}{\kappa }+1,\\
			h_{\diamond }= -\frac{3 \kappa }{64}-\frac{1}{\kappa }+\frac{1}{2},&&\Delta
			_{\bullet }= \frac{16}{\kappa }-2
		\end{eqnarray}
	\end{subequations}
	where the solution colored {\color{blue} blue} is identified with the boundary 1-leg and bulk 2-leg operators:
	\begin{equation}
		h_{\diamond}=h_{1,2},\;\; \Delta_{\bullet}=\Delta_{0,1}
	\end{equation}
	and the fractal dimension of SLE follows from \eqref{df}:
	\begin{equation}
		D_F(\kappa)=2-\Delta_{0,1}=1+\frac{\kappa}{8}
	\end{equation}
	So without any information a priori, SLE arises as a special set of solutions of a generic boundary-bulk-boundary CFT correlation that satisfy the requirement \eqref{assump}.
	
	\smallskip
	
	One may now wonder what other solutions we can get from the cancellation condition \eqref{cancellation}. In fact, if we take
	\begin{equation}
		h_{\vee}=h_{1,2n+1}
	\end{equation}
	namely the boundary operator that emits $2n$ interfaces, we then find four solutions, two of which are
	\begin{subequations}\label{2solleg}
		\begin{eqnarray}
		h_{\diamond}=\frac{n (-\kappa +2 n+4)}{2 \kappa }=h_{1,n+1},&& \Delta_{\bullet}=\frac{(-\kappa +4 n+4) (\kappa +4 n-4)}{8 \kappa }=\Delta_{0,n} \label{solgeo}\\
		h_{\diamond}=-\frac{(\kappa -4)^2-16 n^2}{16 \kappa }=h_{0,n},&& \Delta_{\bullet}=\frac{n (-\kappa +2 n+4)}{\kappa }=\Delta_{1,n+1}\label{sol2}
		\end{eqnarray}
	\end{subequations}
	and the other two have much more complicated expressions that we do note copy here.
	
\begin{figure}[h!]
	\centering
	\begin{subfigure}{0.45\textwidth}
		\centering
			\includegraphics[width=\textwidth]{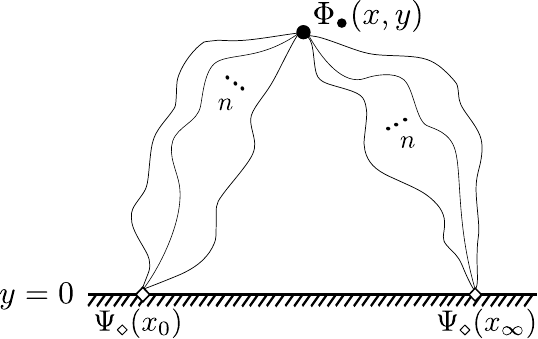}
	\end{subfigure}
	\begin{subfigure}{0.45\textwidth}
		\centering
			\includegraphics[width=\textwidth]{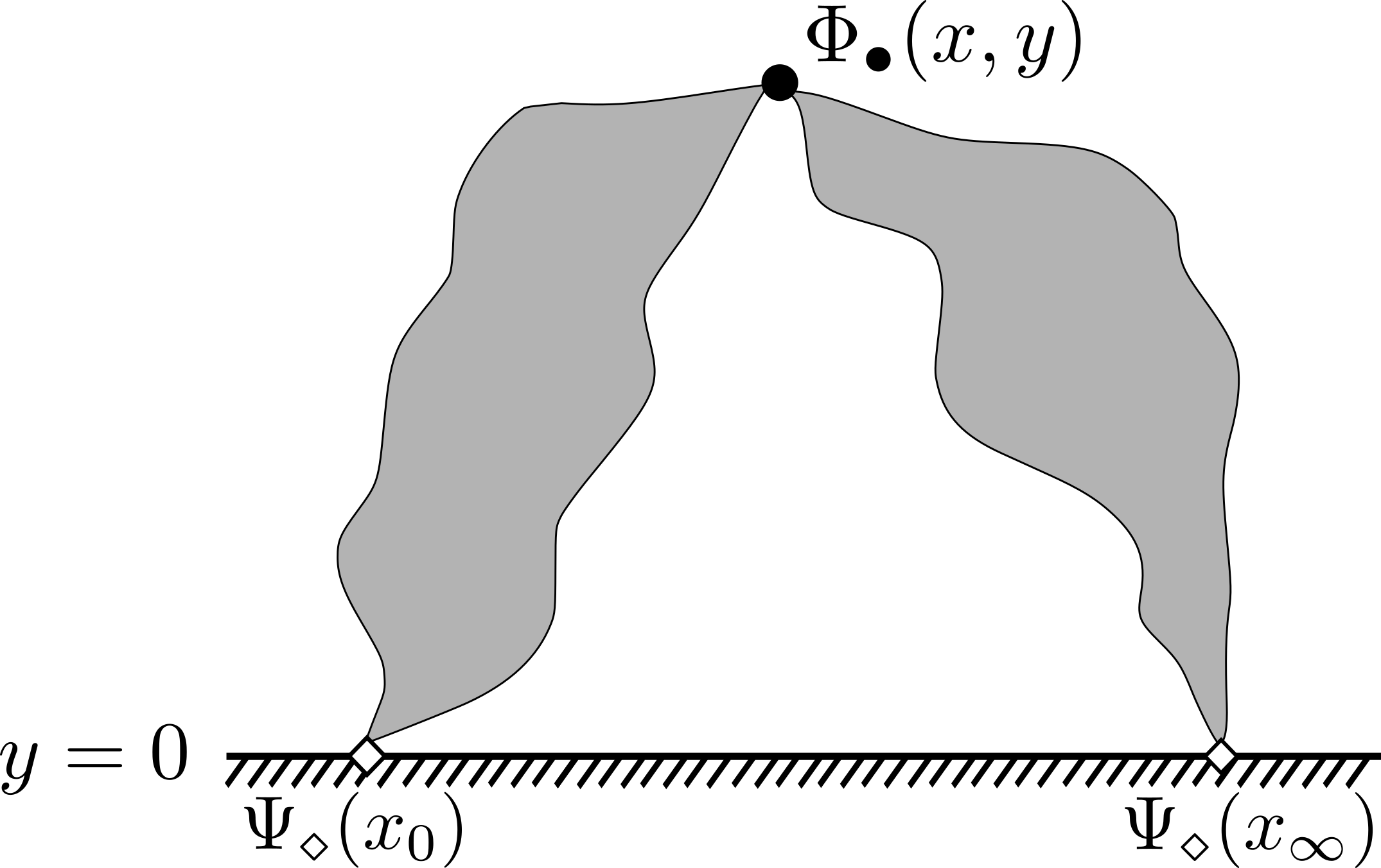}
	\end{subfigure}
	\caption{Left: the configuration of two $n$-leg operators emitting $n$ interfaces from the boundary and meet at a bulk point by a $2n$-leg operator; right: for $n=2$, this is the hull of FK clusters.}
	\label{sol2pic}
\end{figure}

Note first that these two solutions \eqref{2solleg} have the roles of $\Psi_{\diamond},\Phi_{\bullet}$ exchanged since $\Delta=2h$. For the first solution \eqref{solgeo}, there is a clear geometrical interpretation using Coulomb gas language where two boundary $n$-leg operators emit $n$ interfaces which join at a bulk point by a $2n$-leg bulk operator. For example, when $n=2$, these are the hull of Fortuin-Kasteleyn cluster in Potts model with $\kappa=6$ the special case of percolation. See \eqref{sol2pic} for a depiction. In this case, the solutions of the special condition \eqref{assump} goes beyond SLE but involves other geometrical configurations in critical statistical models.\footnote{Some of these are also called multiple SLE. See \cite{Bauer:2006gr}.}

Note that in this case, the boundary operator are Kac operators satisfying null vector equation although in no place we have used this. It is curious that they arise from simplicity of \eqref{assump}. (This might have something to do with taking the leading boundary OPE to be a Kac operator.) We do not know the geometrical interpretation of the second solution \eqref{sol2} but it is interesting it can be identified in Kac indices.

In the above cases, we always specify the leading operator in the boundary OPE and obtain four solutions (each has a continuous parameter). If we simply do not give $h_{\vee}$, then we do not obtain clean analytical solutions. \footnote{We use Mathematica function $\mathsf{Solve}$.} However, this could potentially be studied numerically to understand the full space of solutions to the cancellation conditions \eqref{cancellation} that come from the requirement of \eqref{assump}. What is particularly interesting is that known random geometry such as SLE (including SAW), percolation cluster hull configurations arise naturally from this condition and one can extract their properties such as fractal dimensions from the results.
	
	\section{Outlook: 3D and a new physical principle?}
	
	Although the SLE fractal dimension was known, the conformal bootstrap analysis brings an interesting new perspective to this. The fact that requiring the simple form \eqref{assump} of the correlator leads to fractal dimension is suggestive. This result calls for further understanding and motivates similar exploration in 3D.
	 
	\smallskip
	
	In 3D, everything we said at the beginning of section \ref{bootstrap} still applies. In the case of SAW, the \eqref{resb} from restriction would mean that 
	\begin{equation}\label{chordal3d}
		\langle\Psi_{\diamond}(0)\Phi_{\bullet}(x,y)\Psi_{\diamond}(\infty)\rangle\sim y^{-\Delta_{\bullet}}\chi^{\frac{3}{2}}+\ldots
	\end{equation}
	Amazingly, it has recently been checked numerically in \cite{DenisPaper} that for 3D SAW, the bulk visiting probability density indeed takes the simple form of \eqref{assump}:
	\begin{equation}\label{3dSAW}
		\langle\Psi_{\diamond}(0)\Phi_{\bullet}(x,y)\Psi_{\diamond}(\infty)\rangle\sim y^{-\Delta_{\bullet}}\chi^{\frac{3}{2}}
	\end{equation}
	where the $h_\vee=3$ comes from the requirement of restriction \cite{Dnotes,DenisPaper}. If this is correct, then we can determine the boundary OPE of the 3D SAW bulk operator $\Phi_{\bullet}$ probed in the chordal ensemble \footnote{Since the conformal data $\mathcal{A}_\ell=\mu_{\bullet\ell}C_{\diamond\diamond\ell}$, the boundary-bulk-boundary correlator only probes the operators $\Psi_{\ell}$ in the boundary OPE with $C_{\diamond\diamond\ell}\neq 0$}:
	\begin{equation}\label{3dboedata}
		\{h_\ell\}=\{3, 5, 7,\ldots\}
	\end{equation}
	otherwise the cancellations in the conformal block expansion \eqref{bbbblockglobal} cannot happen. Expanding \eqref{bbbblockglobal} in $\chi$ for $D=3$ with the OPE data \eqref{3dboedata}, $\mathcal{A}_\ell$ can be solved recursively from the cancellations and this gives the set of information of 3D SAW
	\begin{equation}
		\mathcal{A}_\ell\equiv\mu_{\bullet\ell}C_{\diamond\diamond\ell}=\left\{-\frac{3}{4},\frac{45}{128},-\frac{35}{256},\ldots\right\}
	\end{equation}
	where the conformal data $\mu_{\bullet\ell}$ and $C_{\diamond\diamond\ell}$ are coupled together.
	
	In 3D, the sole requirement of \eqref{assump} does not lead to the dimension $h_\diamond,\Delta_{\bullet}$ for the boundary exponent $b$ and fractal dimension $D_F$: in contrast with 2D, without Virasoro symmetry, the coefficients $\mathcal{A}_\ell$ in general dimension had no dependence on $\Delta_{\bullet}$ and the dimension $\Delta_{\bullet}$ only appears in the prefactor $y^{-\Delta_{\bullet}}$, unconstrained by the cancellation. It is however interesting to first ask whether one could numerically implement the idea of the cancellations in \eqref{assump} for 3D, like what we did here analytically in 2D. To further incorporate the information about the bulk and boundary dimensions $h_\diamond,\Delta_{\bullet}$, it is necessary to go beyond the chordal ensemble. The conformal data involved here includes
	\begin{equation}
		\mu_{\bullet\diamond},\;\; C_{\diamond\diamond \vee},\;\; \Delta_{\bullet},\;\; h_{\diamond},\;\; h_{\vee}
	\end{equation}
	One promising possibility is to build a system of correlations involving the chordal ensemble, the loop ensemble \cite{Dnotes} of the bulk 2-point function $\langle\Phi_{\bullet}\Phi_{\bullet}\rangle$ (with two OPE channels \cite{Liendo:2012hy}\footnote{See \cite{Downing:2025wer,Downing:2026lql} for recent bootstrap studies of bulk 2-point functions in 2D boundary loop models.}), and the double chordal ensemble with four $\Psi_{\diamond}$ insertions on the boundary \cite{Bauer:2005jt}, namely:
	\begin{equation}
		\langle\Psi_{\diamond}\Phi_{\bullet}\Psi_{\diamond}\rangle,\;\;\langle\Phi_{\bullet}\Phi_{\bullet}\rangle,\;\; \langle\Psi_{\diamond}\Psi_{\diamond}\Psi_{\diamond}\Psi_{\diamond}\rangle
	\end{equation}
	This system of correlation functions are coupled together in a very similar way to the case of AdS form factor bootstrap \cite{Meineri:2023mps}. In the case of unitary theory, one can formulate a positive semi-definite condition to constrain them, see recent work \cite{Meineri:2025qwz} of a more generic implementation of this program in 2D CFT. For non-unitary theories of geometrical models, negative norm states arise \cite{He:2025clu} and positivity is lost. However, it would be interesting to see whether such a bootstrap system could be further numerically constrained by the requirement \eqref{assump}, and whether that allows to extract the fractal dimension and boundary exponent. Let us mention that some of these exponents have been measured previously from Monte-Carlo simulations \cite{Kennedy_2013,Kennedy_2014,Clisby_2010,Clisby_2010b,Clisby_2016} and from unitary conformal bootstrap in 3D \cite{Shimada:2015gda}.
	
	We see from the 2D analysis that given the boundary leading operator, the requirement of \eqref{assump} gives more than the SLE simple curve solution. In the Coulomb gas operator language, we identified other interface configurations. Other solutions also arise which we do not know what physical context they correspond to. It would be interesting to understand the full space of solutions to the cancellation condition \eqref{cancellation}. (This can also help understand the physical interpretation of the condition \eqref{assump}. See below.) In 2D, SLE directly maps to the loop formulation of lattice $O(n)$ spin models and the same can be formulated in 3D where the $O(n\to 0)$ limit gives the SAW. It would be interesting to see if the numerical simulation done in \cite{DenisPaper} could be carried out for the bulk visiting probability density of other 3D $O(n)$ models, and yields again the simple form of \eqref{assump}.\footnote{We thank Adam Nahum for explaining the 3D loop models.} Moreover, other random objects involving clusters can be defined in the 3D Potts model in its FK cluster formulation. If these can be numerically simulated as the case of SAW in \cite{DenisPaper}, then the simple analysis above for 3D SAW carries over and we obtain some information for their conformal data which could be used for further bootstrap analysis.

	\smallskip
	
	Finally, the even more interesting and fundamental question is: 
	\begin{equation}
		\text{\it What is the physical principle behind the assumption \eqref{assump}?} \nonumber
	\end{equation}
	We find the situation here analogous to the recent study of locality constraints in AdS \cite{Levine:2023ywq,Meineri:2023mps,Levine:2024wqn}. It was known since early work of boundary CFT bootstrap \cite{Liendo:2012hy} that the boundary OPE and conformal block expansion have an apparent singularity at $\chi\to 1$ (corresponding to the case of $x\to 0$ with finite $y$) where nothing physically singular happens. In this case, each conformal block in \eqref{bbbblockglobal} has a cut for $\chi>1$ and the conformal data must conspire to cancel the discontinuity across the cut, recovering the analyticity at $\chi=1$. In recent work \cite{Levine:2023ywq,Meineri:2023mps,Levine:2024wqn}, this requirement is formulated into a set of sum rules on the conformal data. The assumption \eqref{assump} clearly renders the correlation function analytic in this case (leaving only the real physical singularity from the boundary OPE), but appears to be a stronger constraint. Does it give a more constrained space of conformal data than the locality constraints? Given that this simple assumption yields known classes of critical statistical models, there might be an underlying new physical principle that we do not yet understand. A deeper study of this could provide a first-principle based nonperturbative approach to non-unitary CFTs.
	
	\section*{Statement} The calculations in this work was done in the summer of 2021. Motivated by the recent numerical results of \cite{DenisPaper}, the author decided to write up and publish this short note. The writing of the outlook part was also inspired by some other recent (post-2021) development. Please email her if any reference is missing. 
	
	No AI was used in this work.
	
	\section*{Acknowledgement}
	I am grateful to Denis Bernard for introducing to me the interesting topic of SAW CFT. From his early notes \cite{Dnotes}, I learned the CFT operator formulation of the SAW problem, and started thinking about it from a bootstrap perspective. I would like to thank Denis Bernard, Jesper Jacobsen, Adam Nahum and Miguel Paulos for interesting discussions.
	
	\appendix

\section{Virasoro conformal block computation}\label{virblock}

In this appendix, we present the original calculation of Virasoro conformal block for the boundary-bulk-boundary correlation $\langle\Psi_{\diamond}\Phi_{\bullet}\Psi_{\diamond}\rangle$ in \eqref{bbb1} up to level 4. The goal is to fix the global conformal block expansion coefficients $\mathcal{A}_\ell$ in \eqref{bbbblockglobal} using Virasoro conformal symmetry. The strategy is the following.
We first identify the Virasoro descendants \eqref{desl4} of a boundary primary operator $\Psi_{l}$ and their quasi-primary combinations \eqref{desql4} up to level 4. We then take the boundary OPE of $\Phi_{\bullet}$ and assemble the boundary limit $y\to 0$ of $\langle\Psi_{\diamond}\Phi_{\bullet}\Psi_{\diamond}\rangle$ using the boundary 3-point functions. See \eqref{bOPEsum}. By rewriting this expansion using the quasi-primaries as in \eqref{2dSL2R}, we can extract the conformal data $\mu_{\bullet\ell}C_{\diamond\diamond\ell}$ for the quasi-primaries $\ell$ -- eq. \eqref{Avircoeff} -- which are the $\mathcal{A}_\ell$ in the global conformal block expansion \eqref{bbbblockglobal} fixed by Virasoro symmetry.
The Mathematica notebook for this computation is accompanied with the arXiv submission.

\subsection{Virasoro descendants up to level 4}

To compute the Virasoro conformal block of the 3-point function $\langle\Psi_{\diamond}(x_0)\Phi_{\bullet}(x_1,y)\Psi_{\diamond}(x_{\infty})\rangle$, we take the boundary OPE of $\Phi_{\bullet}\sim \Psi_l$ and compute the boundary 3-point functions of the descendants of $\Psi_l$ with $\langle\Psi_{\diamond}|\ldots|\Psi_{\diamond}\rangle$. 

Consider a Virasoro primary operator $\Psi_l$ on the boundary, its Virasoro descendants are given by
\begin{equation}\label{desl4}
	\begin{aligned}
		\text{level 1:}&\;\;L_{-1}\Psi_l\\
		\text{level 2:}&\;\;L_{-1}^2\Psi_l,\;\;L_{-2}\Psi_l\\
		\text{level 3:}&\;\;L_{-1}^3\Psi_l,\;\;L_{-1}L_{-2}\Psi_l,\;\;L_{-3}\Psi_l\\
		\text{level 4:}&\;\;L_{-1}^4\Psi_l,\;\;L_{-1}^2L_{-2}\Psi_l,\;\;L_{-2}^2\Psi_l,\;\;L_{-1}L_{-3}\Psi_l,\;\;L_{-4}\Psi_l
	\end{aligned}
\end{equation}
Since we will use global conformal block to analyze the conformal data, we will write these descendants in the form of quasi-primaries (i.e., global conformal primaries) and the Virasoro block should therefore be written in terms of a sum over global conformal blocks with the relative coefficients fixed by Virasoro symmetry.

\smallskip

At level 2, one can construct a quasi-primary as:
\begin{equation}\label{Adef}
	\tilde{\Psi}_l=A\Psi_l=\Big(L_{-2}-\frac{3}{2(2h+1)}L_{-1}^2\Big)\Psi_l
\end{equation}
where $h$ is the dimension of $\Psi_l$.

At level 3, the first two descendants are therefore $L_{-1}^3\Psi_l$, $L_{-1}L_{-2}\Psi_l=L_{-1}A\Psi_l$, which are the global conformal descendants of $\Psi_l$ and $\tilde{\Psi}_l$. A new quasi-primary at level 3 is given by
\begin{equation}
	\check{\Psi}_l=\Big(L_{-3}-\frac{2}{h}L_{-2}L_{-1}+\frac{1}{h(1+h)}L_{-1}^3\Big)\Psi_l
\end{equation}
since it is annihilated by $L_1$.

At level 4, we first find that $L_{-1}^4\Psi_l,L_{-1}^2L_{-2}\Psi_l,L_{-1}L_{-3}\Psi_l$ can be combined into global conformal descendants of $\Psi_l, \tilde{\Psi}_l, \check{\Psi}_l$. On the other hand, we can find two more quasi-primaries:
\begin{equation}\label{AA}
	\tilde{\tilde{\Psi}}_l=A(h_l+2)A(h_l)\Psi_l
\end{equation}
and
\begin{equation}\label{dd}
	\ddot{\Psi}_l=\Big(L_{-4}-\frac{5}{2(h+3)} L_{-1}L_{-3}+\frac{5}{(h+3)(2h+5)} L_{-1}^2L_{-2}-\frac{15}{4(h+3)(2h+3)(2h+5)} L_{-1}^4\Big)\Psi_l
\end{equation}
Note that in \eqref{AA} we include the argument of $A$ where as in \eqref{Adef},\footnote{this is because $\left[L_1,A\right]\Psi=0$ for whatever $\Psi$ if $A$ is defined with the correct coefficient using the dimension of $\Psi$}
\begin{equation}
	A(h)\equiv L_{-2}-\frac{3}{2(2h+1)}L_{-1}^2
\end{equation}

So up to level 4, we have the following Virasoro descendants given in terms of quasi-primaries or global descendants of quasi-primaries at lower levels:
\begin{equation}\label{desql4}
	\begin{aligned}
		\text{level 1:}&\;\;L_{-1}\Psi_l\\
		\text{level 2:}&\;\;L_{-1}^2\Psi_l,\;\;\tilde{\Psi}_l\\
		\text{level 3:}&\;\;L_{-1}^3\Psi_l,\;\;L_{-1}\tilde{\Psi}_l,\;\;\check{\Psi}_l\\
		\text{level 4:}&\;\;L_{-1}^4\Psi_l,\;\;L_{-1}^2\tilde{\Psi}_l,\;\;\tilde{\tilde{\Psi}}_l,\;\;L_{-1}\check{\Psi}_l,\;\;\ddot{\Psi}_l
	\end{aligned}
\end{equation}

\subsection{Boundary OPE}

Consider the boundary-bulk-boundary three-point function in \eqref{bbb1}
\begin{equation}\label{bbb}
	\langle\Psi_{\diamond}(x_0)\Phi_{\bullet}(x_1,y)\Psi_{\diamond}(x_{\infty})\rangle
\end{equation}
The bulk field $\Phi_{\bullet}$ has a boundary operator expansion
\begin{equation}\label{bOPE}
	\Phi_{\bullet}(x_1,y)\sim\sum_l \frac{\mu_{\bullet l}}{y^{\Delta_\bullet-h_l}}\sum_{\{k\}=0}y^Nb^{(l)}_{\{k\}}L_{-\{k\}}\Psi_l(x_1)
\end{equation}
The $l$ here labels Virasoro primaries which $\sum_l$ sums over. The $\sum_{\{k\}}$ sums over Virasoro descendants with $N$ being the level of $\{k\}$ and $b^{(l)}_{\{0\}}=1$. For the purpose of our calculation, up to level 4, we have the explicit boundary OPE
\begin{equation}\label{bOPEall}
	\begin{aligned}
		\Phi_{\bullet}(x_1,y)\sim&\sum_l\frac{\mu_{\bullet l}}{y^{\Delta_{\bullet}-h_l}}\Bigg(\Psi_l+yb^{(l)}_{L_{-1}}L_{-1}\Psi_l(x_1)+y^2\Big(b^{(l)}_{L_{-2}}L_{-2}\Psi_l+b^{(l)}_{L^2_{-1}}L_{-1}^2\Psi_l\Big)\\
		+&y^3\Big(b^{(l)}_{L_{-3}}L_{-3}\Psi_l+b^{(l)}_{L_{-1}L_{-2}}L_{-1}L_{-2}\Psi_l+b^{(l)}_{L^3_{-1}}L_{-1}^3\Psi_l\Big)\\
		+&y^4\Big(b^{(l)}_{L_{-4}}L_{-4}\Psi_l+b^{(l)}_{L^2_{-1}L_{-2}}L^2_{-1}L_{-2}\Psi_l+b^{(l)}_{L^2_{-2}}L_{-2}^2\Psi_l+b^{(l)}_{L_{-1}L_{-3}}L_{-1}L_{-3}\Psi_l+b^{(l)}_{L^4_{-1}}L_{-1}^4\Psi_l\Big)+\ldots\Bigg)
	\end{aligned}
\end{equation}
 Below we will use conformal Ward identity to fix the coefficients $b^{(l)}_{\{k\}}$.

Inserting \eqref{bOPE} into \eqref{bbb}, we find
\begin{equation}\label{blockbOPE}
	\langle\Psi_{\diamond}(x_0)\Phi_{\bullet}(x_1,y)\Psi_{\diamond}(x_{\infty})\rangle=\sum_{l}\frac{\mu_{\bullet l}}{y^{\Delta_{\bullet}-h_l}}\sum_{\{k\}=0}y^Nb^{(l)}_{\{k\}}\langle\Psi_{\diamond}(x_0)L_{-\{k\}}\Psi_l(x_1)\Psi_{\diamond}(x_{\infty})\rangle
\end{equation}
We have
\begin{equation}\label{bdy3pt}
	\langle\Psi_{\diamond}(x_0)\Psi_l(x_1)\Psi_{\diamond}(x_{\infty})\rangle=\frac{C_{\diamond\diamond l}}{x^{2h_{\diamond}-h_l}_{0\infty}x_{01}^{h_l}x_{\infty 1}^{h_l}}
\end{equation}
For convenience of the analysis, let us take $x_{\infty}\to \infty$ and define the field
\begin{equation}\label{Psiinf}
	\Psi_{\diamond}(\infty)=x^{2h_{\diamond}}_{\infty}\Psi_{\diamond}(x_{\infty})
\end{equation}
Eq. \eqref{blockbOPE} then becomes
\begin{equation}\label{bulkbdyexpasion}
	\langle\Psi_{\diamond}(x_0)\Phi_{\bullet}(x_1,y)\Psi_{\diamond}(\infty)\rangle=\sum_{l}\frac{\mu_{\bullet l}}{y^{\Delta_{\bullet}-h_l}}\sum_{\{k\}=0}y^Nb^{(l)}_{\{k\}}\langle\Psi_{\diamond}(x_0)L_{-\{k\}}\Psi_l(x_1)\Psi_{\diamond}(\infty)\rangle
\end{equation}
By calculating the Virasoro OPE coefficients $b^{(l)}_{k}$ and 3-point functions $\langle\Psi_{\diamond}(x_0)L_{-\{k\}}\Psi_l(x_1)\Psi_{\diamond}(\infty)\rangle$, and re-expressing the expansion using quasi-primaries, we will extract the conformal data $\mu_{\bullet\ell}C_{\diamond\diamond\ell}$ of quasi-primary operators $\ell$ that is used in the global conformal block expansion \eqref{bbbblockglobal}. 

\medskip

\eqref{bulkbdyexpasion} gives an expansion of the boundary-bulk-boundary correlation in in terms of the expansion in $y/x$ (and prefactor). This is in fact the $y\to 0$ limit of the conformal cross ratio as analyze in appendix \ref{globlock}. There, we see that the conformal cross-ratio in this correlator is \eqref{cratio}
\begin{equation}\label{chi}
	\chi^{-1}=\frac{(x_{01}^2+y^2)(x_{\infty 1}^2+y^2)}{x_{0\infty}^2y^2}
\end{equation}
After taking $x_{\infty}\to\infty$, this becomes
\begin{equation}\label{chidef}
	\chi^{-1}=\frac{x^2_{01}+y^2}{y^2}\;.
\end{equation}
The correlator in terms of the global conformal block $f_\ell(\chi)$ expansion (here $\sum_\ell$ sums over global primaries, and we neglect the sum over Virasoro primaries)
\begin{equation}\label{3pt}
	\langle\Psi_{\diamond}(x_0)\Phi_{\bullet}(x_1,y)\Psi_{\diamond}(x_{\infty})\rangle=\frac{\sum_{\ell}\mu_{\bullet \ell}C_{\diamond\diamond \ell}f_\ell(\chi)}{(x^2_{01}+y^2)^{\frac{\Delta_{\bullet}}{2}}(x_{\infty 1}^2+y^2)^{\frac{\Delta_{\bullet}}{2}}x_{0\infty}^{2h_{\diamond}-\Delta_{\bullet}}}
\end{equation}
reduces to
\begin{equation}\label{bbbblock}
	\langle\Psi_{\diamond}(x_0)\Phi_{\bullet}(x_1,y)\Psi_{\diamond}(\infty)\rangle=\frac{\sum_\ell \mu_{\bullet \ell}C_{\diamond\diamond l}f_\ell(\chi)}{(x^2_{01}+y^2)^{\frac{\Delta_{\bullet}}{2}}}=\sum_{\ell}\mu_{\bullet \ell}C_{\diamond\diamond l}f_\ell(\chi)\chi^{\frac{\Delta_{\bullet}}{2}}y^{-\Delta_{\bullet}}
\end{equation}
The $f_\ell(\chi)$ is related to the 2D global conformal block by \eqref{flexpand}.

\subsection{Calculating $\langle\Psi_{\diamond}(x_0)L_{-\{k\}}\Psi_l(x_1)\Psi_{\diamond}(\infty)\rangle$}

For computing the Virasoro conformal block for \eqref{bbb}, we need the expressions of $\langle\Psi_{\diamond}(x_0)L_{-\{k\}}\Psi_l(x_1)\Psi_{\diamond}(\infty)\rangle$ up to level 4. We start with
\begin{equation}
	\langle\Psi_{\diamond}(x_0)\Psi_l(x_1)\Psi_{\diamond}(x_\infty)\rangle=\frac{1}{x_{01}^{h_l}x_{\infty 1}^{h_l}x_{0\infty}^{2h_{\diamond}-h_l}}
\end{equation}
First consider the descendants obtained with $L_{-1}^n$ (suppose $x_1=0$, then $x_{01}=x_0$):
\begin{equation}
	\langle\Psi_{\diamond}|\Psi_{\diamond}(x_0)L_{-1}^n|\Psi_l\rangle=\partial^n_{x_1}\lim_{x_{\infty}\to\infty}x_{\infty}^{2h_{\diamond}}\langle\Psi_{\diamond}(x_0)\Psi_l(x_1)\Psi_{\diamond}(x_\infty)\rangle|_{x_{1}=0}
\end{equation}
we find
\begin{subequations}\label{3ptglobaldescendants}
	\begin{eqnarray}
		\langle\Psi_{\diamond}(x_0)L_{-1}\Psi_l(x_1)\Psi_{\diamond}(\infty)\rangle&=&\frac{C_{\diamond\diamond l}h_l}{x_{01}^{h_l+1}}\\
		\langle\Psi_{\diamond}(x_0)L^2_{-1}\Psi_l(x_1)\Psi_{\diamond}(\infty)\rangle&=&\frac{C_{\diamond\diamond l}h_l(1+h_l)}{x_{01}^{h_l+2}}\\
		\langle\Psi_{\diamond}(x_0)L^3_{-1}\Psi_l(x_1)\Psi_{\diamond}(\infty)\rangle&=&\frac{C_{\diamond\diamond l}h_l(1+h_l)(2+h_l)}{x_{01}^{h_l+3}}\\
		\langle\Psi_{\diamond}(x_0)L^4_{-1}\Psi_l(x_1)\Psi_{\diamond}(\infty)\rangle&=&\frac{C_{\diamond\diamond l}h_l(1+h_l)(2+h_l)(3+h_l)}{x_{01}^{h_l+4}}
	\end{eqnarray}
\end{subequations}
Next consider the descendants obtained with $L_{-2},L_{-3},L_{-4}$. Recall that
\begin{equation}
	\langle\Psi_{\diamond}(x_0)L_{-k}\Psi_l(x_1)\Psi_{\diamond}(x_{\infty})\rangle=\mathcal{L}_{-k}\langle\Psi_{\diamond}(x_0)\Psi_l(x_1)\Psi_{\diamond}(x_{\infty})\rangle
\end{equation}
where $\mathcal{L}_{-k}$ is the differential operator:
\begin{equation}\label{macalL}
	\mathcal{L}_{-k}=\sum_{i=2}^n\bigg(\frac{h_i(k-1)}{(z_i-z_1)^k}-\frac{1}{(z_i-z_1)^{k-1}}\partial_i\bigg)
\end{equation}
We find
\begin{subequations}
	\begin{eqnarray}
		\langle\Psi_{\diamond}(x_0)L_{-2}\Psi_l(x_1)\Psi_{\diamond}(\infty)\rangle&=&\frac{C_{\diamond\diamond l}(h_{\diamond}+h_l)}{x_{01}^{h_l+2}}\\
		\langle\Psi_{\diamond}(x_0)L_{-3}\Psi_l(x_1)\Psi_{\diamond}(\infty)\rangle&=&\frac{C_{\diamond\diamond l}(2h_{\diamond}+h_l)}{x_{01}^{h_l+3}}\\
		\langle\Psi_{\diamond}(x_0)L_{-4}\Psi_l(x_1)\Psi_{\diamond}(\infty)\rangle&=&\frac{C_{\diamond\diamond l}(3h_{\diamond}+h_l)}{x_{01}^{h_l+4}}
	\end{eqnarray}
\end{subequations}

The remaining ones involves multiple Virasoro generators. For these we can use the differential operator repeatedly:
\begin{equation}
	\langle\Psi_{\diamond}(x_0)L_{-m}L_{-k}\Psi_l(x_1)\Psi_{\diamond}(x_{\infty})\rangle=\mathcal{L}_{-m}\mathcal{L}_{-k}\langle\Psi_{\diamond}(x_0)\Psi_l(x_1)\Psi_{\diamond}(x_{\infty})\rangle
\end{equation}
We find
\begin{subequations}
	\begin{eqnarray}
		\langle\Psi_{\diamond}(x_0)L_{-1}L_{-2}\Psi_l(x_1)\Psi_{\diamond}(\infty)\rangle&=&\frac{C_{\diamond\diamond l}(2+h_l)(h_{\diamond}+h_l)}{x_{01}^{h_l+3}}\\
		\langle\Psi_{\diamond}(x_0)L^2_{-1}L_{-2}\Psi_l(x_1)\Psi_{\diamond}(\infty)\rangle&=&\frac{C_{\diamond\diamond l}(h_l^2+5h_l+6)(h_l+h_{\diamond})}{x_{01}^{h_l+4}}\\
		\langle\Psi_{\diamond}(x_0)L_{-1}L_{-3}\Psi_l(x_1)\Psi_{\diamond}(\infty)\rangle&=&\frac{C_{\diamond\diamond l}(3+h_l)(2h_{\diamond}+h_l)}{x_{01}^{h_l+4}}\\
		\langle\Psi_{\diamond}(x_0)L_{-2}L_{-2}\Psi_l(x_1)\Psi_{\diamond}(\infty)\rangle&=&\frac{C_{\diamond\diamond l}\big(h_l^2+2h_l(1+h_{\diamond})+h_{\diamond}(2+h_{\diamond})\big)}{x_{01}^{h_l+4}}
	\end{eqnarray}
\end{subequations}

\subsection{Calculating $b^{(l)}_{\{k\}}$}\label{sectionb}

We want to determine the coefficients $b^{(l)}_{\{k\}}$ with the motivation to construct Virasoro blocks for $\langle\Psi_{\diamond}(x_0)\Phi_{\bullet}\Psi_{\diamond}(x_{\infty})\rangle$.

Consider one conformal family $l$ from \eqref{bOPEall}, we have
\begin{equation}\label{bdyOPE}
	\begin{aligned}
		\Phi_{\bullet}(x_1,y)\sim& y^{-\Delta_{\bullet}+h_l}\bigg(\Psi_l(x_1)+yb_{1}L_{-1}\Psi_l(x_1)+y^2\Big(b_{1,1}L^2_{-1}\Psi_l(x_1)+b_{2}L_{-2}\Psi_l(x_1)\Big)\\
		+&y^3\Big(b_{3}L_{-3}\Psi_l(x_1)+b_{1,2}L_{-1}L_{-2}\Psi_l(x_1)+b_{1,1,1}L_{-1}^3\Psi_l(x_1)\Big)\\
		+&y^4\Big(b_{4}L_{-4}\Psi_l(x_1)+b_{1,1,2}L^2_{-1}L_{-2}\Psi_l(x_1)+b_{2,2}L_{-2}^2\Psi_l(x_1)+b_{1,3}L_{-1}L_{-3}\Psi_l(x_1)+b_{1,1,1,1}L_{-1}^4\Psi_l(x_1)\Big)\\
		+&\ldots\bigg)
	\end{aligned}
\end{equation}
where we have simplified the notation for $b^{(l)}_{\{k\}}$.
Taking the LHS as $\Phi_{\bullet}(x_1,y)=\phi_{\bullet}(z)\phi_{\bullet}(\bar{z})$ with $z=x_1+iy$, and apply the Ward identity with $L_n=\frac{1}{2\pi i}\oint dw w^{n+1}T(w)$, we have
\begin{equation}\label{Lnaction}
	L_n\cdot\Phi_{\bullet}(z,\bar{z})=\big(\mathcal{L}_n+\bar{\mathcal{L}}_n\big)\Phi_{\bullet}(z,\bar{z})
\end{equation}
where
\begin{equation}
	\mathcal{L}_n=z^{n+1}\partial_z+h_{\bullet}(n+1)z^n
\end{equation}
is the differential operator for primary fields and the dimension of $\Phi_{\bullet}$ is $(h_{\bullet},h_{\bullet})$. The way to fix the coefficients $b^{(l)}_{\{k\}}$ is to insert the boundary OPE back on the RHS of \eqref{Lnaction} and therefore one look at the equation
\begin{equation}\label{LRHS}
	\begin{aligned}
		&\Big(\text{Re}\left[(x+i y)^{n+1}\right]\partial_x+\Delta_{\bullet}\text{Re}\left[
		(x+i y)^n\right]+\text{Im}\left[(x+iy)^{n+1}\right]\partial_y\Big)\bigg\{\text{RHS of \eqref{bdyOPE}}\bigg\}\\
		=&L_n\cdot\bigg\{\text{RHS of \eqref{bdyOPE}}\bigg\}
	\end{aligned}
\end{equation}
To do this, we also need the action of $L_n$ on descendants:
\begin{subequations}\label{virasoroactions}
	\allowdisplaybreaks
	\begin{eqnarray}
		L_n\cdot\partial\Psi_{l}(w)&=&\big(w^{n+1}\partial_w+(h_{l}+1)(n+1)w^n\big)\partial\Psi_{l}(w)+h_{l}n(n+1)w^{n-1}\Psi_{l}\\
		L_n\cdot L_{-2}\Psi_{l}(w)&=&\big(w^{n+1}\partial_w+(h_{l}+2)(n+1)w^n\big)L_{-2}\Psi_{l}(w) \\&&+\frac{3n(n+1)}{2}w^{n-1}\partial\Psi_{l}
		+\frac{4h_{l}+\frac{c}{2}}{6}(n+1)n(n-1)w^{n-2}\Psi_{l}\nonumber\\
		L_{n}\cdot\partial^2\Psi_{l}(w)&=&\big(w^{n+1}\partial_w+(h_{l}+2)(n+1)w^n\big)\partial^2\Psi_l(w)\\&&+(2h_l+1)n(n+1)w^{n-1}\partial\Psi_l
		+h_l(n+1)n(n-1)w^{n-2}\Psi_l\nonumber\\
		L_n\cdot L_{-3}\Psi_l(w)&=&\big(w^{n+1}\partial_w+(h_{l}+3)(n+1)w^n\big)L_{-3}\Psi_l(w)\\&&+2n(n+1)w^{n-1}L_{-2}\Psi_l(w)+\frac{5}{6}n(n+1)(n-1)w^{n-2}\partial\Psi_l(w)\nonumber\\
		&&+\frac{c+3h_l}{12}n(n+1)(n-1)(n-2)w^{n-3}\Psi_l(w)\nonumber\\
		L_n\cdot L_{-1}L_{-2}\Psi_l(w)&=&\big(w^{n+1}\partial_w+(h_{l}+3)(n+1)w^n\big)L_{-1}L_{-2}\Psi_l(w)\\
		&&+n(n+1)(h_l+2)w^{n-1}L_{-2}\Psi_l(w)+\frac{3}{2}n(n+1)w^{n-1}\partial^2\Psi_l(w)\nonumber\\
		&&+\frac{c+8h_l+18}{12}n(n+1)(n-1)w^{n-2}\partial\Psi_l(w)\\
		&&+\frac{c+8h_l}{12}n(n+1)(n-1)(n-2)\Psi_l(w)\nonumber\\
		L_n\cdot \partial^3\Psi_l(w)&=&\big(w^{n+1}\partial_w+(h_{l}+3)(n+1)w^n\big)\partial^3\Psi_l(w)\\&&+(3h_l+1)n(n+1)(n-1)w^{n-2}\partial\Psi_l(w)+3(h_l+1)n(n+1)w^{n-1}\partial^2\Psi_l(w)\nonumber\\
		&&+h_ln(n+1)(n-1)(n-2)w^{n-3}\Psi_l(w)\nonumber\\
		L_n\cdot L_{-4}\Psi_l(w)&=&\big(w^{n+1}\partial_w+(h_{l}+4)(n+1)w^n\big)L_{-4}\Psi_l(w)\\
		&&+\frac{5}{2}n(n+1)w^{n-1}L_{-3}\Psi_l(w)+n(n+1)(n-1)w^{n-2}L_{-2}\Psi_l(w)\nonumber\\
		&&+\frac{7}{24}n(n+1)(n-1)(n-2)w^{n-3}\partial\Psi_l(w)\\
		&&+\frac{5c+8h_l}{120}n(n+1)(n-1)(n-2)(n-3)w^{n-4}\Psi_l(w)\nonumber\\
		L_n\cdot L^2_{-1}L_{-2}\Psi_l(w)&=&\big(w^{n+1}\partial_w+(h_{l}+4)(n+1)w^n\big)L^2_{-1}L_{-2}\Psi_l(w)\\
		&&+(5+2h_l)n(n+1)w^{n-1}L_{-1}L_{-2}\Psi_l(w)+\frac{3}{2}n(n+1)w^{n-1}\partial^3\Psi_l(w)\nonumber\\
		&&+(h_l+2)n(n+1)(n-1)w^{n-2}L_{-2}\Psi_l(w)+\frac{36+c+8h_l}{12}n(n+1)(n-1)w^{n-2}\partial^2\Psi_l(w)\nonumber\\
		&&+\frac{9+c+8h_l}{6}n(n+1)(n-1)(n-2)w^{n-3}\partial\Psi_l(w)\\
		&&+\frac{c+8h_l}{12}n(n+1)(n-1)(n-2)(n-3)w^{n-4}\Psi_l(w)\nonumber\\
		L_n\cdot \partial^4\Psi_l(w)&=&\big(w^{n+1}\partial_w+(h_{l}+4)(n+1)w^n\big)\partial^4\Psi_l(w)\\
		&&+2n(n+1)(3+2h_l)w^{n-1}\partial^3\Psi(w)+2n(n+1)(n-1)(2+3h_l)w^{n-2}\partial^2\Psi(w)\nonumber\\
		&&+(1+4h_l)n(n+1)(n-1)(n-2)w^{n-3}\partial\Psi_l(w)\\
		&&+h_ln(n+1)(n-1)(n-2)(n-3)w^{n-4}\Psi_l(w)\nonumber\\
		L_n\cdot L_{-2}^2\Psi_l(w)&=&\big(w^{n+1}\partial_w+(h_{l}+4)(n+1)w^n\big)L_{-2}^2\Psi_l(w)\\
		&&+3n(n+1)w^{n-1}L_{-1}L_{-2}\Psi_l(w)-\frac{3}{2}n(n+1)w^{n-1}L_{-3}\Psi_l(w)\nonumber\\
		&&+\frac{8+c+8h}{6}n(n+1)(n-1)w^{n-2}L_{-2}\Psi_l(w)+\frac{5}{8}n(n+1)(n-1)(n-2)w^{n-3}\partial\Psi_l(w)\nonumber\\
		&&+\frac{c+8h_l}{40}n(n+1)(n-1)(n-2)(n-3)w^{n-4}\Psi_l(w)\nonumber\\
		L_n\cdot L_{-1}L_{-3}\Psi_l(w)&=&\big(w^{n+1}\partial_w+(h_{l}+4)(n+1)w^n\big)L_{-1}L_{-3}\Psi_l(w)\\
		&&+2n(n+1)w^{n-1}L_{-1}L_{-2}\Psi_l(w)+(h_l+3)n(n+1)w^{n-1}L_{-2}\Psi_l\nonumber\\
		&&+\frac{1}{2}n(n+1)(n-1)w^{n-2}L_{-2}\Psi_l(w)+\frac{5}{24}n(n+1)(n-1)w^{n-2}\partial^2\Psi_l\nonumber\\
		&&+\frac{10+c+3h_l}{12}n(n+1)(n-1)(n-2)w^{n-3}\partial\Psi_l\\
		&&+\frac{c+3h_l}{12}n(n+1)(n-1)(n-2)(n-3)w^{n-4}\Psi_l(w)\nonumber
	\end{eqnarray}
\end{subequations}

We now use these actions on the RHS of \eqref{LRHS} to obtain the coefficients $b^{(l)}_{\{k\}}$. The leading term in $y$ trivially match for all $L_n$. Next, of order $y$ we have
\begin{equation}\label{b1coeff}
	b^{(l)}_{L_{-1}}=0
\end{equation}
and the next order $y^2$ we find\footnote{$c-10h_l+2ch_l+16h_l^2=16(h_l-h_{12})(h_l-h_{21})$}
\begin{equation}\label{bexpressions}
	b^{(l)}_{L^2_{-1}}=-\frac{c+2h_l-12\Delta_{\bullet}}{2(c-10h_l+2ch_l+16h_l^2)},\;\;b^{(l)}_{L_{-2}}=-\frac{4(h_l^2-h_l+\Delta_{\bullet}+2h_l\Delta_{\bullet})}{(c-10h_l+2ch_l+16h_l^2)}
\end{equation}
At order $y^3$ we find
\begin{equation}
	b^{(l)}_{L^3_{-1}}=b^{(l)}_{L_{-1}L_{-2}}=b^{(l)}_{L_{-3}}=0
\end{equation}
At order $y^4$ we find
\footnotesize
\begin{equation}\label{b4coeff}
	\begin{aligned}
		b_{1,1,1,1}=&\Big(8 (c+8 h_l-1) (2 h_l
		(c+8 h_l-5)+c) (2 h_l (5 c+8
		h_l-41)+15 c+66)\Big)^{-1}\Big(-24 (5 c-3) \Delta _{\bullet } (c-6 \Delta _{\bullet
		}+2)\\&+4 h_l^2 (13 c-96 \Delta _{\bullet
		}-27)+4 h_l (12 \Delta _{\bullet } (-9 c+24
		\Delta _{\bullet }-5)+c (7 c+10)+19)+(c-1) c (5
		c+22)+32 h_l^3\Big)\\
		b_{1,1,2}=&\Big((c+8
		h_l-1) (2 h_l (c+8 h_l-5)+c)
		(2 h_l (5 c+8 h_l-41)+15 c+66)\Big)^{-1}\Big(-24 \Delta _{\bullet }^2 (2 h_l+3) (5 c+8
		h_l-3)\\&+2 \Delta _{\bullet } (2 h_l (-4 h_l
		(3 c+8 h_l-101)+c (5 c+54)-287)+3 c (5
		c-3)+30)+2 (h_l-1) h_l (c+2
		h_l-10) (5 c+8 h_l-3)\Big)\\
		b_{2,2}=&\Big((c+8 h_l-1) (2
		h_l (c+8 h_l-5)+c) (2 h_l (5 c+8
		h_l-41)+15 c+66)\Big)^{-1}\Big(8 (3 (c-1) \Delta _{\bullet } (5 \Delta
		_{\bullet }+2)+h_l^4 (5 c+32 \Delta _{\bullet
		}-51)\\&+2 h_l^3 (2 \Delta _{\bullet } (5 c+8
		\Delta _{\bullet }-47)+c+45)+h_l^2 (2
		\Delta _{\bullet } (2 (5 c-19) \Delta _{\bullet }+9
		c+41)-c-53)+2 (4 \Delta _{\bullet
		}+1) h_l ((5 c+13) \Delta _{\bullet }-3
		c+3)+8 h_l^5)\Big)\\
		b_{1,3}=&\Big((c+8 h_l-1) (2 h_l
		(c+8 h_l-5)+c) (2 h_l (5 c+8
		h_l-41)+15 c+66)\Big)^{-1}\Big(24 \Delta _{\bullet }^2 (4 h_l (5 c+24
		h_l-4)+30 c-15)\\&-4 \Delta _{\bullet } (2 h_l
		(4 h_l (5 c+8 h_l+104)+c (5
		c+28)-336)+3 c (5 c-2)+36)-2 (h_l-1)
		h_l (4 h_l (5 c+8 h_l-52)+c (5
		c-122)+72)\Big)\\
		b_4=&\Big((c+8 h_l-1) (2 h_l (c+8
		h_l-5)+c) (2 h_l (5 c+8
		h_l-41)+15 c+66)\Big)^{-1}\Big(8 \Delta _{\bullet } (9 (c^2+2)+h_l
		(2 h_l (2 h_l (5 c+8 h_l+23)\\
		&+c
		(c+23)+207)+3 c (3 c+8)-366))-24 \Delta
		_{\bullet }^2 (2 h_l (2 h_l (c+8
		h_l+31)+14 c-23)+33 c-15)\\
		&+4
		(h_l-1) h_l (h_l (2 h_l (5 c+8
		h_l-37)+(c-4) c-54)+3 ((c-22)
		c+12))\Big)
	\end{aligned}
\end{equation}
\normalsize

\subsection{Leading terms in the block on the boundary}

Inserting the expressions \eqref{b1coeff}--\eqref{b4coeff} into \eqref{bulkbdyexpasion}, we find
\begin{equation}\label{bOPEsum}
	\begin{aligned}
		&\langle\Psi_{\diamond}(x_0)\Phi_{\bullet}(x_1,y)\Psi_{\diamond}(\infty)\rangle\\=&\sum_l\hat{\mu}_{\bullet l}\hat{C}_{\diamond\diamond l}y^{-\Delta_{\bullet}}\Big(\frac{y}{x_{01}}\Big)^{h_l}\Bigg(1-
		\Big(\frac{y}{x_{01}}\Big)^2
		\frac{h_l (h_l (c+10 h_l+8 h_{\diamond
			}-6)+c-8 h_{\diamond })+4 \Delta
			_{\bullet } (h_l (h_l+4 h_{\diamond
			}-1)+2 h_{\diamond})}{2 (2 h_l
			(c+8 h_l-5)+c)}\\
		&+\Big(\frac{y}{x_{01}}\Big)^4\Big(8 (c+8 h_l-1)
		(2 h_l (c+8 h_l-5)+c) (2 h_l
		(5 c+8 h_l-41)+15 c+66)\Big)^{-1}\\&\times\Big(96 (c-1) \Delta _{\bullet } h_{\diamond } (3 c+2
		\Delta _{\bullet }+2 (5 \Delta _{\bullet }+2)
		h_{\diamond }+14)+4 h_l^6 (165 c+160 \Delta
		_{\bullet }+320 h_{\diamond }-627)\\&+4 h_l^5 (4
		\Delta _{\bullet } (29 c+8 \Delta _{\bullet
		}-167)+8 h_{\diamond } (29 c+96 \Delta _{\bullet
		}-167)+c (27 c+356)+128 h_{\diamond
		}^2-1583)\\&+h_l^4 (8 \Delta _{\bullet } (2 (5
		c-51) \Delta _{\bullet }+5 c (c+19)-238)+64
		h_{\diamond }^2 (5 c+32 \Delta _{\bullet }-51)+16
		h_{\diamond } (8 \Delta _{\bullet } (17 c+8 \Delta
		_{\bullet }-79)\\&+5 c (c+19)-238)+c (c (5
		c+457)-1258)+14276)+2 h_l^3 (8 \Delta _{\bullet }
		(2 (c+45) \Delta _{\bullet }+c (8 c-53)+617)\\&+64
		h_{\diamond }^2 (2 \Delta _{\bullet } (5 c+8
		\Delta _{\bullet }-47)+c+45)+16 h_{\diamond }
		(\Delta _{\bullet } (4 (5 c-47) \Delta _{\bullet
		}+c (5 c+186)-379)+c (8 c-53)+617)\\&+c (c (15
		c+197)+206)-3442)+h_l^2 (-8 \Delta _{\bullet }
		(2 (c+53) \Delta _{\bullet }+c (3 c-19)+826)\\&+64
		h_{\diamond }^2 (2 \Delta _{\bullet } (2 (5 c-19)
		\Delta _{\bullet }+9 c+41)-c-53)+16 h_{\diamond
		} (\Delta _{\bullet } (4 (9 c+41) \Delta _{\bullet
		}+c (49 c+267)+736)\\&+(19-3 c) c-826)+c (c (55
		c+19)+574)+648)+2 h_l (3 (c-1) (c (5 c+22)-8
		\Delta _{\bullet } (3 c+2 \Delta _{\bullet
		}+14))\\&+64 (4 \Delta _{\bullet }+1)
		h_{\diamond }^2 ((5 c+13) \Delta _{\bullet }-3
		c+3)+8 h_{\diamond } (\Delta _{\bullet } (4
		(25-7 c) \Delta _{\bullet }+c (63 c+179)+586)\\&-6 (c-1)
		(3 c+14)))+800 h_l^7\Big)
		+\ldots\Bigg)
	\end{aligned}
\end{equation}
The next step is to rewrite this expansion in terms of $SL(2,\mathbb{R})$ primaries (quasi-primaries) so that we can identify the conformal data $\mu_{\bullet\ell}C_{\diamond\diamond\ell}$ in the global conformal block expansion \eqref{bbbblock}.

\subsection{$SL(2,\mathbb{R})$ assembly}\label{sl2r}

Let us now separate the boundary OPE \eqref{bdyOPE} into $SL(2,\mathbb{R})$ primaries. The Virasoro primary $\Psi_l$ is naturally a quasi-primary. At order $y^2$ we find the next quasi-primary
\begin{equation}
	\tilde{\Psi}_l=A\Psi_l=\Big(L_{-2}-\frac{3}{2(2h_l+1)}L_{-1}^2\Big)\Psi_l
\end{equation}
which has norm
\begin{equation}
	\langle A\Psi_l|A\Psi_l\rangle=\frac{8(h_l-h_{12})(h_l-h_{21})}{1+2h_l}
\end{equation}
At order $y^4$ we have two more quasi-primaries as in \eqref{AA} and \eqref{dd}. Let us write them more explicitly:
\begin{equation}
	\begin{aligned}
		\tilde{\tilde{\Psi}}_l&=\Big(L_{-2}^2-\frac{3}{2h+1}L_{-4}-\frac{3 (2 h+3)}{(2 h+1) (2 h+5)}L_{-1}^2L_{-2}+\frac{3}{2h+1}L_{-1}L_{-3}+\frac{9}{4(2h+5)(2h+1)}L_{-1}^4\Big)\Psi_l\\
		\ddot{\Psi}_l&=\Big(L_{-4}-\frac{5}{2(h+3)} L_{-1}L_{-3}+\frac{5}{(h+3)(2h+5)} L_{-1}^2L_{-2}-\frac{15}{4(h+3)(2h+3)(2h+5)} L_{-1}^4\Big)\Psi_l
	\end{aligned}
\end{equation}

\medskip

So we rewrite \eqref{bdyOPE} as
\begin{equation}\label{phibulletquasi}
	\begin{aligned}
		&\Phi_{\bullet}(x_1,y)\sim y^{-\Delta_{\bullet}+h_l}\\ \times&\Bigg(\Psi_l(x_1)+y^2\Big(\beta_{11}L^2_{-1}\Psi_l(x_1)+\beta_{\tilde{2}}\tilde{\Psi}_l(x_1)\Big)
		+y^4\Big(\beta_{\tilde{\tilde{4}}}\tilde{\tilde{\Psi}}_l(x_1)+\beta_{\ddot{4}}\ddot{\Psi}_l+\text{descendants of $\Psi_l,\tilde{\Psi}_l$}\Big)+\ldots\Bigg)\\
		=&y^{-\Delta_{\bullet}+h_l}\\
		\times&\Bigg(\Psi_l(x_1)+y^2\Big(\beta_{11}L^2_{-1}\Psi_l(x_1)+\beta_{\tilde{2}}\tilde{\Psi}_l(x_1)\Big)
		+y^4\Big(\beta_{\tilde{\tilde{4}}}\tilde{\tilde{\Psi}}_l(x_1)+\beta_{\ddot{4}}\ddot{\Psi}_l+\beta_{1111}L_{-1}^4\Psi_l+\beta_{11\tilde{2}}L_{-1}^2\tilde{\Psi}_l+\ldots\Big)+\ldots\Bigg)
	\end{aligned}
\end{equation}
where the descendants of $\Psi_l,\tilde{\Psi}_l$ clearly should be included into their $SL(2,\mathbb{R})$ conformal blocks so the coefficients $\beta_{11},\beta_{1111},\frac{\beta_{11\tilde{2}}}{\beta_{\tilde{2}}}$ are determined by global conformal symmetry.

Comparing \eqref{phibulletquasi} with \eqref{bdyOPE}, we can fix the coefficients $\beta$'s using the $b$'s. At level 2, we find
\begin{equation}
	\beta_{\tilde{2}}=-\frac{4 \left(\Delta _{\bullet }+h_l \left(2 \Delta
		_{\bullet }+h_l-1\right)\right)}{2 h_l \left(c+8
		h_l-5\right)+c},\;\;\beta_{11}=
	-\frac{1}{4 h_l+2}
\end{equation}
At level 4, we find
\footnotesize
\begin{equation}
	\begin{aligned}
		\beta_{\tilde{\tilde{4}}}=&\Big((c+8 h_l-1) (2 h_l (c+8
		h_l-5)+c) (2 h_l (5 c+8
		h_l-41)+15 c+66)\Big)^{-1}\Big(8 (3 (c-1) \Delta _{\bullet } (5 \Delta
		_{\bullet }+2)\\&+h_l^4 (5 c+32 \Delta _{\bullet
		}-51)+2 h_l^3 (2 \Delta _{\bullet } (5 c+8
		\Delta _{\bullet }-47)+c+45)+h_l^2 (2 \Delta
		_{\bullet } (2 (5 c-19) \Delta _{\bullet }+9
		c+41)-c-53)\\&+2 (4 \Delta _{\bullet }+1)
		h_l ((5 c+13) \Delta _{\bullet }-3 c+3)+8
		h_l^5)\Big)\\
		\beta_{\ddot{4}}=&\frac{4 \left(h_l+3\right) \left(2 \Delta _{\bullet } \left(2
			h_l+3\right) \left(c+2 h_l+2\right)+\left(h_l-1\right) h_l
			\left(c+2 h_l-10\right)-12 \Delta _{\bullet }^2 \left(2
			h_l+3\right)\right)}{\left(2 h_l+1\right) \left(c+8
			h_l-1\right) \left(2 h_l \left(5 c+8 h_l-41\right)+15
			c+66\right)}\\
		\beta_{1111}=&\frac{1}{8 \left(4 h_l \left(h_l+2\right)+3\right)}\\
		\beta_{11\tilde{2}}=&\frac{2 \left(\Delta _{\bullet }+\left(2 \Delta _{\bullet
			}-1\right) h_l+h_l^2\right)}{\left(2 h_l+5\right) \left(2
			(c-5) h_l+c+16 h_l^2\right)}
	\end{aligned}
\end{equation}
\normalsize
It is straightforward to see that
\begin{equation}
	\frac{\beta_{11\tilde{2}}}{\beta_{\tilde{2}}}=-\frac{1}{4h_l+10}
\end{equation}
agreeing with the expression of $\beta_{11}$ if we replace $h_{l}\to h_l+2$.

\bigskip

What we are interested in is the expansion of the correlator $\langle\Psi_{\diamond}\Phi_{\bullet}\Psi_{\diamond}\rangle$ in terms of quasi-primaries, in particular the coefficients in front of it which is fixed by Virasoro symmetry. This is just our tedious way to compute the Virasoro conformal block of this correlator.\footnote{Since we only have the global block expression in terms of the cross-ratio $\chi$, we use this tedious expansion on the boundary in terms of $y/x_{01}$ to obtain the relative coefficients (fixed by Virasoro symmetry) among different global blocks in the Virasoro block, and then use these coefficients back in the $\chi$ expansion to assemble the Virasoro block in terms of $\chi$} We need the 3-point functions
\begin{equation}\label{3ptdescendants}
	\begin{aligned}
		\langle\Psi_{\diamond}(x_0)\Psi_{\diamond}(\infty)\tilde{\Psi}_l(x_1)\rangle&=\frac{\hat{C}_{\diamond\diamond l}}{x^{h_l+2}_{01}}\frac{h_l^2-h_l+2h_{\diamond}+4h_lh_{\diamond}}{2(1+2h_l)}\\
		\langle\Psi_{\diamond}(x_0)\Psi_{\diamond}(\infty)\tilde{\tilde{\Psi}}_l(x_1)\rangle&=\frac{\hat{C}_{\diamond\diamond l}}{x^{h_l+4}_{01}}\frac{h_l^3 (8 h_{\diamond }+2)+h_l^2 (16
			h_{\diamond }^2+20 h_{\diamond }-1)+h_l (48
			h_{\diamond }^2+4 h_{\diamond }-2)+h_l^4+4
			h_{\diamond } (5 h_{\diamond }+1)}{4 (2
			h_l+1) (2 h_l+5)}\\
		\langle\Psi_{\diamond}(x_0)\Psi_{\diamond}(\infty)\ddot{\Psi}_l(x_1)\rangle&=\frac{\hat{C}_{\diamond\diamond l}}{x^{h_l+4}_{01}}\frac{h_l (h_l (8 h_{\diamond}-1)+h_l^2+12
			h_{\diamond })}{4 (2 h_l+3) (2
			h_l+5)}\\
		\langle\Psi_{\diamond}(x_0)\Psi_{\diamond}(\infty)L_{-1}^2\tilde{\Psi}_l(x_1)\rangle&=\frac{\hat{C}_{\diamond\diamond l}}{x^{h_l+4}_{01}}\frac{(h_l^2+5 h_l+6) (h_l (4 h_{\diamond
			}-1)+h_l^2+2 h_{\diamond })}{4 h_l+2}\\
		\langle\Psi_{\diamond}(x_0)L^4_{-1}\Psi_l(x_1)\Psi_{\diamond}(\infty)\rangle&=\frac{\hat{C}_{\diamond\diamond l}}{x_{01}^{h_l+4}}h_l(1+h_l)(2+h_l)(3+h_l)
	\end{aligned}
\end{equation}

\medskip

Inserting \eqref{phibulletquasi} into $\langle\Psi_{\diamond}\Phi_{\bullet}\Psi_{\diamond}\rangle$ we get the same expression as \eqref{bOPEsum}. But in the $SL(2,\mathbb{R})$ perspective we have
\begin{equation}\label{2dSL2R}
	\begin{aligned}
		&\langle\Psi_{\diamond}(x_0)\Phi_{\bullet}(x_1,y)\Psi_{\diamond}(\infty)\rangle=
		y^{-\Delta_{\bullet}}\sum_l\mu_{\bullet l}C_{\diamond\diamond l}\\
		\times&\Bigg\{\Big(\frac{y}{x_{01}}\Big)^{h_l}\Big(1-\frac{y^2}{x^2_{01}}\frac{h_l(1+h_l)}{2(2h_l+1)}+\frac{y^4}{x_{01}^4}\frac{h_l (h_l+1) (h_l+2)
			(h_l+3)}{8 (4 h_l^2+8 h_l+3)}+\ldots\Big)\\
		&+\tilde{A}_2\Big(\frac{y}{x_{01}}\Big)^{h_l+2}\Big(1-\frac{y^2}{x_{01}^2}\frac{(h_l+2)(h_l+3)}{4h_l+10}+\ldots\Big)\\
		&+\tilde{\tilde{A}}_4\Big(\frac{y}{x_{01}}\Big)^{h_l+4}\Big(1+\ldots\Big)\\
		&+\ddot{A}_4\Big(\frac{y}{x_{01}}\Big)^{h_l+4}\Big(1+\ldots\Big)\ldots\Bigg\}
	\end{aligned}
\end{equation}
where 
\footnotesize
\begin{equation}\label{Avircoeff}
	\begin{aligned}
		\tilde{A}_2&=-\frac{2 \left(4 h_l h_{\diamond }+h_l^2-h_l+2
			h_{\diamond}\right) \left(\Delta _{\bullet }+2
			\Delta _{\bullet } h_l+h_l^2-h_l\right)}{\left(2
			h_l+1\right) \left(2 c h_l+c+16 h_l^2-10
			h_l\right)}\\
		\tilde{\tilde{A}}_4&=\Big((2 h_l+1) (2
		h_l+5) (c+8 h_l-1) (2 h_l (c+8
		h_l-5)+c) (2 h_l (5 c+8
		h_l-41)+15 c+66)\Big)^{-1}\\&\times\Big(2 (h_l (h_l+4 h_{\diamond }-1)+2
		h_{\diamond }) (h_l (h_l+4 h_{\diamond
		}+3)+10 h_{\diamond }+2) (3 (c-1) \Delta
		_{\bullet } (5 \Delta _{\bullet }+2)\\&+h_l^4
		(5 c+32 \Delta _{\bullet }-51)+2 h_l^3 (2
		\Delta _{\bullet } (5 c+8 \Delta _{\bullet
		}-47)+c+45)+h_l^2 (2 \Delta _{\bullet }
		(2 (5 c-19) \Delta _{\bullet }+9
		c+41)-c-53)\\&+2 (4 \Delta _{\bullet
		}+1) h_l ((5 c+13) \Delta _{\bullet }-3
		c+3)+8 h_l^5)\Big)\\
		\ddot{A}_4&=\frac{h_l (h_l+3) (h_l (h_l+8 h_{\diamond
			}-1)+12 h_{\diamond }) (2 \Delta _{\bullet
			} (2 h_l+3) (c+2
			h_l+2)+(h_l-1) h_l (c+2
			h_l-10)-12 \Delta _{\bullet }^2 (2
			h_l+3))}{(2 h_l+1) (2
			h_l+3) (2 h_l+5) (c+8 h_l-1)
			(2 h_l (5 c+8 h_l-41)+15 c+66)}
	\end{aligned}
\end{equation}
\normalsize

The three coefficients $\tilde{A}_2,\tilde{\tilde{A}}_4,\ddot{A}_4$ gives us the ratio of coefficients $\mu_{\bullet l}C_{\diamond\diamond l}$ in a global conformal block expansion between the quasi-primaries $\tilde{\Psi}_l,\tilde{\tilde{\Psi}}_l,\ddot{\Psi}$ with the Virasoro primary $\Psi_l$, which is fixed completely by Virasoro symmetry. We can now use these coefficients in the global conformal block expansion of $\langle \Psi_{\diamond}\Phi_{\bullet}\Psi_{\diamond}\rangle$ in \eqref{bbbblockglobal} and \eqref{general}.

\section{Global conformal block in the chordal ensemble}\label{globlock}

In this appendix, we summarize the calculation of global conformal block expansion for boundary-bulk-boundary correlation which applies to the case we consider in this work. The original calculation was done in \cite{Karch:2018uft} and we reproduce here the key steps in the context of our problem. The punchline is the global conformal block of in eq. \eqref{flexpand}.

\subsection{Conformal invariant boundary-bulk-boundary correlation}

We consider generic dimension $d$ and start by writing down the generic form of conformally invariant boundary-bulk-boundary correlation $\langle\Psi_{\diamond}(x_0)\Phi_{\bullet}(x,y)\Psi_{\diamond}(x_{\infty})\rangle$. This is most easily done using the null projective cone formalism \cite{Mack:1969rr} where the null vector $X^{M}$ in $\mathbb{R}^{d+1,1}$ is related to the Euclidian coordinate $(x^{i},y)$ by
\begin{equation}
	(X^+,X^{-},X^{\mu})=(1,x^2,x^{i},y)
\end{equation}
For CFT with a boundary at $y=0$ \cite{Liendo:2012hy}, the symmetry breaking $SO(d+1,1)\to SO(d,1)$ is implemented by the transformation leaving the vector 
\begin{equation}
	V=(0,0,0,\ldots,1)
\end{equation}
invariant, since $X\cdot V=0$ reduced to the Euclidean section $y=0$. Therefore in addition to the usual bulk invariants $X\cdot Y$, we also have $X\cdot V$ to construct the conformal invariants.

\smallskip

Now suppose we have boundary operator $\Psi(\hat{X})$ with
\begin{equation}
	\hat{X}=(X^+,X^-,X^i,0)=(1,x^2,x^i,0)
\end{equation}
then we find
\begin{equation}
	\hat{X}\cdot V=0
\end{equation}
which does not enter the correlation functions. Therefore when we consider purely boundary correlation functions, no invariants of the kind $\hat{X}\cdot V$ enters the construction of correlation functions. We just have the usual $SO(d,1)$ invariants constructed using the boundary vectors $\{\hat{X}\}$, which gives the usual conformal invariance results on $\mathbb{R}^{d-1}$.

\bigskip

Consider then two identical boundary operators $\Psi_{\diamond}(\hat{X}_0)$, $\Psi_{\diamond}(\hat{X}_\infty)$ and a bulk operator $\Phi_{\bullet}(X_1)$, we can write down invariants
\begin{equation}
	X_1\cdot V,\;\;X_1\cdot \hat{X}_0,\;\; X\cdot \hat{X}_\infty, \;\;\hat{X}_0\cdot\hat{X}_\infty
\end{equation}
where
\begin{equation}
	X_1=(1,x_1^2+y^2,x_1^i,y),\;\; X_0=(1,x_0^2,x_0^{i},0)
\end{equation}
We can write the conformally invariant boundary-bulk-boundary three-point function
\begin{equation}\label{bbb3alt}
	\begin{aligned}
		\langle\Phi_{\bullet}(X_1)\Psi_{\diamond}(\hat{X}_0)\Psi_{\diamond}(\hat{X}_\infty)\rangle
		=&\frac{f(\chi)}{(-2X_1\cdot\hat{X}_0)^{\frac{\Delta_{\bullet}}{2}}(-2X_1\cdot\hat{X}_\infty)^{\frac{\Delta_{\bullet}}{2}}(-2\hat{X}_0\cdot\hat{X}_\infty)^{h_{\diamond}-\frac{\Delta_{\bullet}}{2}}}
	\end{aligned}
\end{equation}
where we have defined the cross-ratio
\begin{equation}\label{cratio}
	\chi^{-1}=\frac{(-2X_1\cdot\hat{X}_0)(-2X_1\cdot\hat{X}_\infty)}{(X_1\cdot V)^2(-2\hat{X}_0\cdot \hat{X}_\infty)}=\frac{(x^2_{01}+y^2)(x^2_{1\infty}+y^2)}{x^2_{0\infty}y^2}
\end{equation}
In terms of Euclidean coordinate, \eqref{bbb3alt} corresponds to
\begin{equation}\label{bbb3pt}
	\langle\Phi_{\bullet}(\vec{x}_1,y)\Psi_{\diamond}(\vec{x}_0,0)\Psi_{\diamond}(\vec{x}_\infty,0)\rangle=\frac{f(\chi)}{(x^2_{01}+y^2)^{\frac{\Delta_{\bullet}}{2}}(x^2_{1\infty}+y^2)^{\frac{\Delta_{\bullet}}{2}}x_{0\infty}^{2h_{\diamond}-\Delta_{\bullet}}}
\end{equation}

For convenience we will take $x_{\infty}=\infty$ mostly and define the field at infinity
\begin{equation}
	\Psi_{\diamond}(\infty)=x^{2h_{\diamond}}_{x_{\infty}}\Psi_{\diamond}(x_{\infty})
\end{equation}
and then the cross-ratio becomes
\begin{equation}
	\chi=\frac{y^2}{x_{01}^2+y^2}
\end{equation}
and \eqref{bbb3pt} becomes
\begin{equation}\label{bbbblock2}
	\langle\Psi_{\diamond}(x_0)\Phi_{\bullet}(x_1,y)\Psi_{\diamond}(\infty)\rangle=\frac{f(\chi)}{(x^2_{01}+y^2)^{\frac{\Delta_{\bullet}}{2}}}\;.
\end{equation}
Note that the boundary limit corresponds to $\chi\to0$.

\subsection{Boundary OPE and conformal block}

Eq. \eqref{bbbblock2} gives the most generic form of a boundary-bulk-boundary 3-point function and the function $f(\chi)$ further has a conformal block expansion, which corresponds to the boundary OPE of the bulk operator $\Phi_{\bullet}$. 
Consider the operator $\Phi_{\bullet}(x_1,y)$, it can be expanded by a series of boundary operators $\Psi_\ell$
\begin{equation}\label{bbOPE}
	\begin{aligned}
		\Phi_{\bullet}(\vec{x}_1)=&\sum_\ell\mu_{\bullet \ell}D\left[y,\partial_{x_1}\right]\Psi_\ell(x_1)\\
		=&\sum_\ell\mu_{\bullet \ell}y^{-\Delta_{\bullet}+h_\ell}\Psi_{\ell}(x_1)+\text{descendants}
	\end{aligned}
\end{equation}
where $\sum_{\ell}$ is over all the $SO(d,1)$ primaries $\Psi_\ell(x_1)$ and $\mu_{\bullet \ell}$ is the bulk-boundary coupling which appears in the bulk-boundary 2-point function $\langle\Phi_{\bullet}\Psi_{\ell}\rangle$. We can define the conformal block expansion of the function $f(\chi)$ as:
\begin{equation}\label{ffl}
	f(\chi)=\sum_\ell\mu_{\bullet \ell}C_{\diamond\diamond \ell}f_{\ell}(\chi)
\end{equation}
where $C_{\diamond\diamond \ell}$ corresponds to the boundary 3-point structure constant.
Inserting \eqref{bbOPE} into the boundary-bulk-boundary correlation, we see the leading behavior for a certain conformal family $\Psi_\ell$:
\begin{equation}\label{bbehavior}
	\langle\Psi_{\diamond}(x_0)\Phi_{\bullet}(x_1,y)\Psi_{\diamond}(\infty)\rangle\sim\frac{\mu_{\bullet \ell}C_{\diamond\diamond \ell}}{y^{\Delta_{\bullet}}}\Big(\frac{y}{x_{01}}\Big)^{h_\ell}
\end{equation}
which comes from evaluating the boundary 3-point function
\begin{equation}
	\langle\Psi_{\diamond}(x_0)\Psi_{\ell}(x_1)\Psi_{\diamond}(\infty)\rangle=\frac{C_{\diamond\diamond \ell}}{x^{h_\ell}_{01}}
\end{equation}
This means the conformal block $f_\ell(\chi)$ has the asymptotic behavior
\begin{equation}\label{fasym}
	f_\ell(\chi)\sim \chi^{\frac{h_\ell-\Delta_{\bullet}}{2}}(1+\ldots)
\end{equation}
which we will use below to fix the solution of Casimir equation.

\subsection{Conformal block $f_\ell(\chi)$ from Casimir equation}

The conformal Casimir operator on the boundary is given by
\begin{equation}
	\hat{C}=-\frac{1}{2}\hat{L}_{AB}\hat{L}^{AB}
\end{equation}
where
\begin{equation}
	\hat{L}_{AB}=\hat{X}_A\frac{\partial}{\partial \hat{X}^B}-\hat{X}_B\frac{\partial}{\partial \hat{X}^A}
\end{equation}
with $A,B=+,-,1,...d-1$.
Its eigenvalue on a boundary conformal multiplet is given by
\begin{equation}
	\hat{C}|\hat{\Psi}|=|\hat{\Psi}|\hat{C}=\lambda_{h}|\hat{\Psi}|
\end{equation}
with
\begin{equation}
	\lambda_{h}=h(h-d+1)
\end{equation}
for scalar operators. $|\hat{\Psi}|$ indicate the projection onto the corresponding conformal multiplet. The boundary-bulk-boundary 3-point function can then be written as
\begin{equation}
	\begin{aligned}
		\langle\Phi_{\bullet}(x_1,y)\Psi_{\diamond}(x_0)\Psi_{\diamond}(\infty)\rangle=\sum_{\Psi_l}\langle\Phi_{\bullet}(x_1,y)|\Psi_\ell|\Psi_{\diamond}(x_0)\Psi_{\diamond}(\infty)\rangle
	\end{aligned}
\end{equation}
where
\begin{equation}\label{blockfl}
	\begin{aligned}
		\langle\Phi_{\bullet}(x_1,y)|\Psi_\ell|\Psi_{\diamond}(x_0)\Psi_{\diamond}(\infty)\rangle=&\frac{\mu_{\bullet \ell}C_{\diamond\diamond \ell}}{(x_{01}^2+y^2)^{\frac{\Delta_{\bullet}}{2}}}f_\ell(\chi)
	\end{aligned}
\end{equation}
Acting the Casimir operator and going through a very long and tedious calculation, we arrive at the differential equation for $f_\ell(\chi)$
\begin{equation}\label{Casf}
	\begin{aligned}
		&4\chi^2(\chi-1)f''_\ell(\chi)+2\chi\left[d-3+2\chi+2\Delta_{\bullet}(\chi-1)\right]f'_\ell(\chi)\\
		&+\left[\Delta_{\bullet}(d-1)+\Delta_{\bullet}^2(\chi-1)+h_\ell(h_\ell-d+1)\right]f_\ell(\chi)=0
	\end{aligned}
\end{equation}
This can be easily converted to a hypergeometric differential equation and we find the generic solution:
\begin{equation}\label{globalblock}
	\begin{aligned}
		f_\ell(\chi)=&C_1\chi^{\frac{1}{2}(d-1-h_\ell-\Delta_{\bullet})}{}_2F_1\bigg(\frac{1}{2}(d-1-h_\ell),\frac{1}{2}(d-1-h_\ell),\frac{1}{2}(d+1-2h_\ell),\chi\bigg)\\
		+&C_2\chi^{\frac{1}{2}(h_\ell-\Delta_{\bullet})}{}_2F_1\bigg(\frac{h_\ell}{2},\frac{h_\ell}{2},\frac{3}{2}-\frac{d}{2}+h_\ell,\chi\bigg)
	\end{aligned}
\end{equation}

Recall the asymptotic behavior \eqref{fasym}. We therefore choose the solution of the block
\begin{equation}
	f_\ell(\chi)=
	\chi^{\frac{1}{2}(h_\ell-\Delta_{\bullet})}{}_2F_1\bigg(\frac{h_\ell}{2},\frac{h_\ell}{2},\frac{3}{2}-\frac{d}{2}+h_\ell,\chi\bigg)
\end{equation}
which is the generic d conformal block for boundary-bulk-boundary 3-point function.
In the case of 2D the global block is given by
\begin{equation}\label{flexpand}
	\begin{aligned}
		f_\ell(\chi)=&\chi^{\frac{h_\ell-\Delta_{\bullet}}{2}}{}_2F_1\bigg(\frac{h_\ell}{2},\frac{h_\ell}{2},\frac{1}{2}+h_\ell,\chi\bigg)\\
		=&\chi^{\frac{h_\ell-\Delta_{\bullet}}{2}}\bigg(1+\frac{h_\ell^2}{2(1+2h_\ell)}\chi+\frac{h_\ell^2(2+h_\ell)^2}{8(1+2h_\ell)(3+2h_\ell)}\chi^2+\ldots\bigg)
	\end{aligned}
\end{equation}
	
\bibliographystyle{utphys}
\bibliography{bootstrap_SLE}
	
\end{document}